\documentclass[10pt,aps,prd,preprintnumbers,showpacs,nofootinbib,notitlepage,twocolumn,superscriptaddress]{revtex4-1}

\usepackage{amsmath, amssymb,braket}
\usepackage[dvipsnames]{xcolor}
\usepackage{color}
\usepackage{float}
\usepackage{graphicx}
\usepackage{subfigure}
\usepackage{natbib}
\usepackage{adjustbox}
\usepackage{xspace}
\usepackage{lipsum}
\usepackage{tikz}
\usetikzlibrary{shapes,arrows}
\usepackage[colorlinks=true
,urlcolor=blue
,anchorcolor=blue
,citecolor=blue
,filecolor=blue
,linkcolor=red
,menucolor=blue
,hyperfootnotes=false,
,linktocpage=true
,pdfproducer=medialab
,pdfa=true
]{hyperref}

\newcommand\orcid[1]{\href{http://orcid.org/#1}{\adjustbox{trim={-.15\width} {0\height} {-.15\width} {0\height},clip}{\includegraphics[height=10pt]{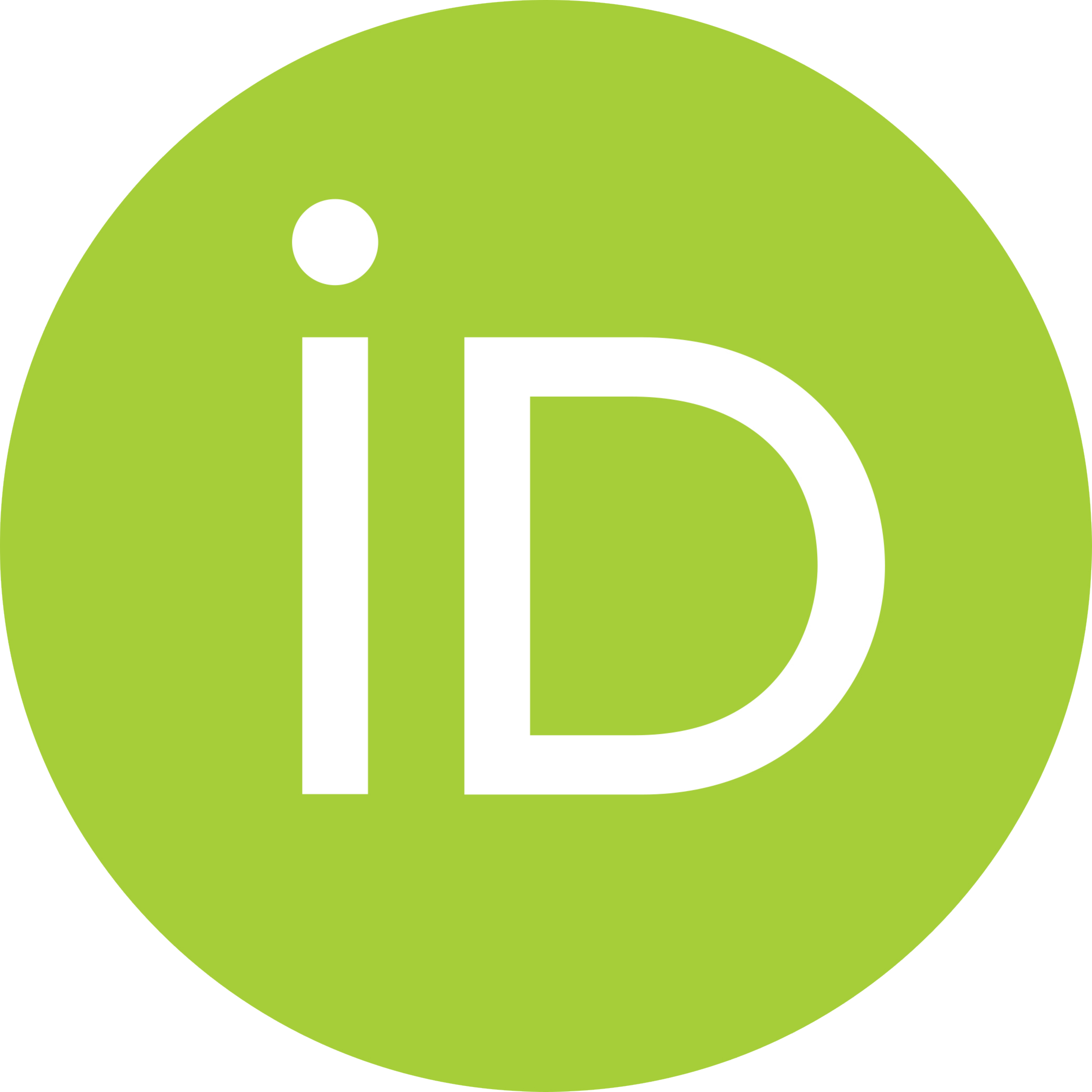}}}}

\def\CLASS{\textsc{CLASS}\xspace}
\def\DH{\textsc{DarkHistory}\xspace}

\defcitealias{paperI}{Paper~I}
\defcitealias{paperII}{Paper~II}

\begin{document}

\title{A unified framework for exotic injections on the cosmic microwave background III. \\
Forecasting the sensitivity of CMB anisotropies and spectral distortions \\
to exotic energy injection}

\preprint{MIT-CTP/6164}
\preprint{CERN-TH-2026-311}
\author{Vivian Poulin\orcid{0000-0002-9117-5257}}
\affiliation{Laboratoire Univers \& Particules de Montpellier (LUPM), CNRS \& Universit\'e de Montpellier (UMR-5299), Place Eug\`ene Bataillon, F-34095 Montpellier Cedex 05, France}
\affiliation{Theoretical Physics Department, CERN, CH-1211 Geneva 23, Switzerland}
\author{Wenzer Qin\orcid{0000-0001-7849-6585}}
\affiliation{Center for Cosmology and Particle Physics, Department of Physics, New York University, New York, NY 10003, USA}
\author{Tracy R.~Slatyer\orcid{0000-0001-9699-9047}}
\affiliation{Center for Theoretical Physics -- a Leinweber Institute, Massachusetts Institute of Technology, Cambridge, MA 02139, USA}
\begin{abstract}
    \noindent
    This article is the third in a series developing a unified framework for predicting the effects of exotic energy injection on cosmic microwave background (CMB) anisotropies and spectral distortions. We use our newly-developed code \textsc{ExoCLASS-DH} to combine Planck 2018 constraints with forecasts for the proposed FOSSIL mission, taking dark matter decaying to $e^+e^-$ or two photons as representative examples. Our forecasts include marginalization over a model for foregrounds (neglecting spatial dependence) and the astrophysical Compton-$y$ monopole. For decays to $e^+e^-$, we project that FOSSIL could strengthen lifetime bounds by more than an order of magnitude at MeV masses. Interestingly, this gain comes from the cascade-induced residual distortion, differing from the standard $\mu$ and Compton-$y$ templates, that our new treatment includes for the first time: for decaying DM, energy injection into heating alone adds essentially no information once the astrophysical $y$ contribution is marginalized over. Including the distortion from $1+z<4$ strengthens the lifetime reach by nearly half a decade. With foregrounds and the astrophysical Compton-$y$ monopole known, futuristic configurations could reach lifetimes of $\tau_\chi\sim10^{28}$~s for decays to $e^+e^-$ at masses up to $1$~GeV. However, foreground degeneracies limit the improvement at higher masses and for photon decays for long lived particles. On the other hand, spectral distortions represent the best probe of electromagnetic decays before recombination regardless of decay products. Improvement in foreground modeling, e.g.~using spatial information, could allow for greater sensitivity across a broad range of parameter space. These results establish the importance of predicting the full cascade spectrum through the present epoch when assessing future sensitivity to exotic energy injection.
\end{abstract}

\maketitle

\section{Introduction}

The nearly perfect blackbody spectrum of the cosmic microwave background (CMB), together with the CMB's temperature and polarization anisotropies, provide complementary records of injection of energetic particles into the cosmic plasma. Such particles typically cool and thermalize with the background via a series of interactions that may produce secondary particles and heat, ionize, and/or excite the gas, and the secondary particles in turn cool according to a similar trajectory; we refer to the resulting sequence of interactions as a ``cascade''.   
Additional ionization changes the free-electron fraction $x_e(z)$ and the visibility function, leaving an imprint on the anisotropies.  
Energy deposited as heat or extra photons changes the CMB specific intensity as a function of frequency.  
Spectral-distortion measurements therefore act as a calorimetric probe, while also retaining information about the injected particles and their cooling cascade through residual nonthermal features~\cite{COBE_FIRAS_Fixsen,Chluba:2019nxa}.  
A joint analysis of these observables can consequently distinguish injection histories that produce similar ionization signals and reduce degeneracies with cosmological and reionization parameters~\cite{Lucca:2019rxf,Liu:2023nct}.

The central observational difficulty is that the heating-induced distortion sourced at late times is predominantly a $y$-type spectral distortion and is therefore degenerate with the uncertain astrophysical $y$-type signal generated by reionization and structure formation~\cite{Hill:2015tqa,Dolag:2015dta}.  The presence of exotic heating alone consequently does not guarantee that a spectral-distortion measurement will add information beyond CMB anisotropies once foregrounds are marginalized.  Inverse Compton emission from the cooling particles, and the interactions of the cascade with the neutral gas, however, produce a residual distortion with a distinct frequency dependence --- which we refer to as the non-$y$ distortion --- which can retain information about the injected particles~\cite{Liu:2023nct}.  
Previous calculations identified this feature and showed that its amplitude can potentially lie within the sensitivity of future spectrometers, but did not assess it in a joint anisotropy--spectroscopy forecast with marginalization over foregrounds and the late-time astrophysical $y$ distortion from reionization and structure formation. Quantifying this complementarity is the goal of this work.

On the observational side, a PIXIE-like configuration has long served as a benchmark for spectral-distortion forecasts \cite{Lucca:2019rxf,2011JCAP...07..025K}.  
The current limits on the classic $\mu$-type and $y$-type distortions of the CMB monopole come from recent reanalyses of the COBE/FIRAS data, $|\langle\mu\rangle|<4.7\times10^{-5}$~\cite{Bianchini:2022dqh} and $\langle y\rangle<5.2\times10^{-6}$~\cite{Sabyr:2025hwd,Fabbian:2025txv} at 95\% confidence.  They are about two and three times stronger than the original FIRAS limits~\cite{COBE_FIRAS_Fixsen}, mostly thanks to a component separation that accounts for the spatial variation of the Galactic foregrounds, fitting the spectrum of each sky pixel instead of the sky-averaged spectrum~\cite{Sabyr:2025hwd}.  The $y$ limit lies within a factor of three of the expected late-time contribution, $y\approx2\times10^{-6}$~\cite{Hill:2015tqa}. 
The balloon-borne spectrometer BISOU is aiming at a first detection of the expected $y$ distortion from known astrophysics, with a forecasted signal-to-noise ratio of about $5$ for a five-day flight, before atmospheric effects are accounted for~\cite{Maffei:2021xur}.  

Here we consider instead FOSSIL (FTS fOr CMB Spectral diStortIon expLoration), a space mission concept proposed to ESA that would measure the absolute spectrum of the CMB monopole between $50$~GHz and $2$~THz with a Fourier-transform spectrometer, with a sensitivity that is about three orders of magnitude better than that of COBE/FIRAS \cite{Cyr:2026pic,FOSSIL:2026mis}.  From the frequency dependence of the monopole alone, the collaboration forecasts $\sigma(\mu)\simeq1.5\times10^{-8}$ and $\sigma(y)\sim5\times10^{-9}$, with the uncertainty on $\mu$-type distortions improving to $\sigma(\mu)\sim5\times10^{-9}$ once the spatial information is used \cite{FOSSIL:2026mis}.  

This paper completes a three-part series that supplies a new framework for spectral distortions arising from primordial energy injections.  \citetalias{paperI} develops the calculation of spectral distortions at $1+z<4$, which was previously omitted from the post-recombination calculation with the public \DH code \cite{Liu:2023fgu}, in part because a prompt-cooling approximation employed throughout \DH no longer holds for part of the cooling cascade in this redshift range.  \citetalias{paperII} presents and validates the new \textsc{ExoCLASS-DH} implementation, including both a complete and precise (but slower) \emph{full interface} between the two codes, and a \emph{fast interface} relying on a linear (transfer-function) approximation that is suitable for parameter inference.  Here we use the fast interface to forecast the sensitivity of CMB anisotropies and spectral-distortion measurements, and to quantify the effect of adding the low-redshift spectral-distortion calculation of \citetalias{paperI}.

We take a dark matter (DM) component $\chi$ decaying through $\chi\to e^+e^-$ or $\chi\to\gamma\gamma$ as representative examples of exotic energy injection. Both the fast and full pipelines can also handle other Standard Model final states, using the standard \DH approximation that the signal arises primarily from photons and $e^+e^-$ injection rather than the (typically smaller) branching ratios into nuclei and antinuclei (the energy injection from neutrinos and antineutrinos is negligible in the redshift and energy range we consider). 
The resulting particle cascade modifies both $x_e(z)$ and the matter temperature $T_m(z)$ and generates a contribution to the $y$ distortion from exotic heating, together with a characteristic high-frequency tail.  Existing anisotropy limits and spectral calculations indicate particularly large allowed distortions for injected electrons in the MeV range \cite{Slatyer:2016qyl,Poulin:2016anj,Liu:2023nct}.  Decays that release their energy before recombination, with lifetimes below $\sim10^{12}$~s, are instead constrained by spectral distortions alone, and both the current limits and the reach of future spectrometers have been studied extensively in that regime \cite{Hu:1993gc,Chluba:2011hw,Chluba:2013wsa,Chluba:2013pya,Poulin:2016anj,Lucca:2019rxf,Chluba:2020oip,Bolliet:2020ofj,Acharya:2018iwh,Acharya:2019uba,Acharya:2021zhq}.  

Our framework is not limited to particle decays: the same tools can describe, for example, DM annihilation \cite{Slatyer:2015jla}, or primordial-black-hole evaporation or accretion \cite{Stocker:2018avm,AliHaimoud:2016mbv}. 
The code developed in this series of works can in principle also be used to treat photon injection from dark-photon conversion
\cite{Arsenadze:2024darkphoton}, but we have focused in this series of papers on injections of particles with energies above the keV scale, and the version of \DH we employ is not suited for the study of injections below the CMB peak energy.

We organize the analysis around two tests.  The first fixes the unstable fraction to $f_\chi=1$ (i.e.~$100\%$ of the DM decays with a common lifetime) and constrains the lifetime $\tau_\chi$ as a function of the mass $m_\chi$, from $2$~MeV for $e^+e^-$ and $10$~keV for photons up to $1$~TeV.  The second holds $m_\chi$ fixed at two benchmark values, $7.2$~MeV and $100$~GeV, and varies $f_\chi$ and $\tau_\chi$, allowing the decaying species to be a subdominant component of dark matter.  We compare the constraints from Planck 2018 alone with forecasts for Planck combined with FOSSIL, under assumptions on our knowledge of the astrophysical foregrounds and of the astrophysical $y$ distortion that range from realistic to ideal.  Our FOSSIL mock likelihood is built from the existing \texttt{MontePython} spectral distortion likelihood, originally intended for the PIXIE proposal, with foreground configurations adjusted to reproduce FOSSIL $\mu$ and $y$ sensitivities (Sec.~\ref{sec:fossil}). 
We caution that this is not an official FOSSIL collaboration model, and we will show that the foregrounds significantly affect sensitivity over much of the parameter space, so foreground modeling will be an important direction for improvement in future work.  

The Planck constraints are obtained by Markov-chain sampling of the real data; the Planck+FOSSIL forecasts combine the Planck posterior with a Fisher analysis of the spectral-distortion likelihood, which we validate against Markov chains in Appendix~\ref{app:fisher}. Our forecasts include the post-reionization ($1+z<4$) contribution to the distortion computed in \citetalias{paperI}, whose impact we quantify by comparison with the distortion integrated down to $1+z=4$. For comparison, we also show results that include only the heating-induced distortions, as in the previous \textsc{ExoCLASS} treatment ($\mu$ and $y$ only; \citetalias{paperII}), to illustrate the impact of our full treatment.

The remainder of this paper is organized as follows.  Section~\ref{sec:model} summarizes the \textsc{ExoCLASS-DH} calculation, defines the decay model, and describes the parameter scans and the Planck likelihood.  Section~\ref{sec:fossil} presents the FOSSIL mock likelihood: the sensitivity and channels, the treatment of the foregrounds and of the late-time $y$ monopole, the Fisher forecast method, and the redshift coverage of the spectral distortion.  In Sec.~\ref{sec:results} we present the forecasts, computed with the full distortion including the post-reionization ($1+z<4$) contribution of \citetalias{paperI}, and quantify the impact of the latter.  We conclude in Sec.~\ref{sec:conclusion}.  Appendix~\ref{app:datasets} compares the Planck-only bounds obtained with the Planck 2018, Planck PR4 and ground-based CMB data sets, Appendix~\ref{app:calib} calibrates the spectral-distortion likelihood against the published $\mu$ and $y$ forecasts, Appendix~\ref{app:fisher} validates the Fisher forecast against Markov chains, and Appendix~\ref{app:fishertable} lists the forecast bounds.

\section{CMB spectral distortion from exotic decays}
\label{sec:model}

\subsection{\textsc{ExoCLASS-DH}: a brief summary}
\label{sec:sd}

For each set of parameters we compute the following observables: the angular power spectra of the CMB temperature, polarization and lensing, and the sky-averaged spectrum of the CMB.  The latter is described by its departure from a blackbody at the present CMB temperature,
\begin{equation}
    \Delta I_\nu\equiv I_\nu-B_\nu(T_{\rm CMB}).
    \label{eq:total-distortion}
\end{equation}
Heat released into the plasma is redistributed by Compton scattering, and the photon spectrum responds with a temperature shift, a chemical potential $\mu$, a Compton parameter $y$, or an intermediate shape, depending on the epoch of the release.  \CLASS computes this thermal response with the Green's-function method \cite{Chluba:2013vsa,Chluba:2015hma,Lucca:2019rxf},
\begin{equation}
 \begin{aligned}
  \Delta I_\nu^{\rm th}&=\int_{z_{\rm min}}^{\infty}dz'\,\frac{1}{\rho_\gamma(z')}\frac{dQ}{dz'}\,\mathcal{G}_{\rm th}(\nu,z'),\\
  \mathcal{G}_{\rm th}(\nu,z')&=\frac{J_g(z')}{4}\,G(\nu)+1.401\,J_\mu(z')\,M(\nu)\\
  &\quad+\frac{J_y(z')}{4}\,Y(\nu)+R(\nu,z').
 \end{aligned}
 \label{eq:green}
\end{equation}
Here $dQ/dz'=n_B\dot Q/[(1+z')H(z')]$ is the net heating of the photons per unit physical volume and per unit redshift, from standard sources (adiabatic cooling of the baryons and acoustic dissipation) and from the exotic injection. Here  $\dot Q$ is the heating rate per baryon, as in \citetalias{paperI} and \citetalias{paperII}, $n_B$ is the physical baryon number density, $\rho_\gamma$ is the CMB energy density, and frequencies and intensities are quoted today.  $G$, $M$ and $Y$ are respectively the spectral shapes corresponding to a unit temperature shift $g=\Delta T/T_{\rm CMB}$, a chemical potential $\mu$, and a Compton-$y$ distortion. The numerical prefactors convert a fractional energy release into these amplitudes, and the branching ratios $J_a(z')$, $a\in\{g,\mu,y\}$, give the share of the energy released at $z'$ that goes into each shape.  The thermal residual $R(\nu,z')$ is the part of the response not captured by the three shapes, mostly at the $\mu$--$y$ transition.  

We use the \texttt{exact} branching ratios of \CLASS, obtained by projecting the Green's function of Ref.~\cite{Chluba:2013vsa} onto $G$, $M$ and $Y$ at the FOSSIL frequencies of Sec.~\ref{sec:fossil}, and keep the two principal components of the thermal residual $R$ best measured given the FOSSIL noise. We use the \textsc{ExoCLASS-DH} fast interface option \texttt{exact\_y}, described in \citetalias{paperII}, and consequently the $y$ term is replaced by the Compton energy exchange between the photons and the gas, weighted by $J_y$, computed from $T_m(z)$ and $x_e(z)$; above $z\simeq8\times10^3$, where \CLASS sets the gas temperature to its tight-coupling steady state, the exotic part of this exchange is taken equal to the injected heat. The integral in Eq.~\eqref{eq:green} runs down to $z_{\rm min}=0.01$ (Sec.~\ref{sec:coverage}).  In addition, the cascade photons that are neither absorbed nor thermalized leave a nonthermal spectrum, the cascade-induced non-$y$ residual of \citetalias{paperI} and \citetalias{paperII}, which is distinct from $R$.

An energy injection thus modifies both types of CMB observables: the energy deposited into ionization and excitation changes the free-electron fraction $x_e(z)$, and thereby the anisotropies, while the deposited heat raises the matter temperature $T_m(z)$ and the $\mu$ and $y$ distortions, and the escaping cascade photons add the non-$y$ residual.

We isolate the part of the distortion sourced by the exotic energy injection,
\begin{equation}
    \Delta I_\nu^\chi \equiv
    \Delta I_\nu^{\Lambda{\rm CDM}+\chi}
    -\Delta I_\nu^{\Lambda{\rm CDM}},
    \label{eq:exotic-distortion}
\end{equation}
where the two spectra on the right hand side in Eq.~\eqref{eq:exotic-distortion} are evaluated at the same cosmological parameters and with the same reionization prescription.  The full likelihood, which we will describe in Section~\ref{sec:fossil}, includes both the standard $\Lambda$CDM distortion and $\Delta I_\nu^\chi$.

We compute the observables with the fast \textsc{ExoCLASS-DH} interface introduced and validated in \citetalias{paperII}.  Updated \DH transfer functions map the injected $e^+e^-$ or photon spectrum onto energy deposited into ionization, excitation, heating, and continuum photons; a separate transfer function supplies the residual non-$y$ distortion \cite{Slatyer:2015kla,Liu:2019bbm,paperII}.  \CLASS evolves the perturbed $x_e(z)$ and $T_m(z)$ histories, computes the temperature, polarization, and lensing spectra, and evaluates the thermal distortion of Eq.~\eqref{eq:green}.  Because the cascade is precomputed, a call takes less than two seconds, about twice a standard \CLASS run (see the computational-cost appendix of \citetalias{paperII}). \citetalias{paperII} compared the fast interface with the full interface: the total distortion, including standard contributions, agrees to within $2\%$ for most benchmarks and $\sim7\%$ for all of them (benchmarks are taken from Ref.~\cite{Liu:2023nct} and are based on models that are on the boundary of exclusion from the CMB anisotropies); the total exotic  distortion generally agrees within around $10\%$ but can diverge by up to $45\%$ for decay to low-energy (keV-scale) photons, driven by the $y$-distortion term; the cascade-induced non-$y$ residual always agrees within $15\%$. Thus the largest offsets are in the thermal $y$ contribution, for low-energy photon injection and (to a lesser degree) for $e^+e^-$ decays at tens to hundreds of MeV.

That validation used the detector-independent \texttt{sharp\_sharp} prescription for the branching ratios, which sends all the energy into $g$, $\mu$ or $y$ with sharp transitions at $z_{\rm th}\simeq2\times10^6$ and $z_{\mu y}=5\times10^4$, and sets $R=0$.  The \texttt{exact} and \texttt{sharp\_sharp} prescriptions give decay templates that agree to better than $0.1\%$ in the long-lived particle scan (which is the region where the fast interface of \citetalias{paperII} is relevant). At lifetimes of $10^{10}$--$10^{11}$~s, however, the FOSSIL fraction bounds are up to $1$~dex weaker with \texttt{sharp\_sharp}, which counts the intermediate distortion as $y$, where it is absorbed by $y_{\rm late}$.

\subsection{Decay model}
\label{sec:decay}

We consider particles of mass $m_\chi$ and lifetime $\tau_\chi$ that decay through $\chi\to e^+e^-$ or $\chi\to\gamma\gamma$.  We define $f_\chi$ as the mass fraction of DM capable of undergoing this decay. The physical mass density of the decaying DM at redshift $z$ is therefore
\begin{equation}
    \rho_\chi(z)=f_\chi\rho_{\rm \chi,0}(1+z)^3
    e^{-t(z)/\tau_\chi},
    \label{eq:decay-density}
\end{equation}
where $\rho_{\rm \chi,0}$ is the present day density of DM and $t(z)$ is the age of the Universe.  The corresponding electromagnetic power injected per physical volume is
\begin{equation}
    \left.\frac{dE}{dV\,dt}\right|_{\rm inj}
    = \frac{f_\chi\rho_{\rm \chi,0}}{\tau_\chi}(1+z)^3
      e^{-t(z)/\tau_\chi}.
    \label{eq:decay-injection}
\end{equation}
For $\tau_\chi\gg t_0$, where $t_0\equiv t(z=0)$, the exponential depletion is negligible, $f_\chi$ coincides with the present-day unstable fraction, and the leading signal amplitude for a given mass scales as $f_\chi/\tau_\chi$.  For shorter lifetimes, the surviving fraction today is instead $f_\chi e^{-t_0/\tau_\chi}$.  Each daughter particle has total energy $m_\chi/2$.  For $e^+e^-$ its kinetic energy is $m_\chi/2-m_e$, so the channel is open for $m_\chi\geq2m_e$, and we consider $2~{\rm MeV}\leq m_\chi\leq1~{\rm TeV}$.  Photons have no threshold, and we consider $10~{\rm keV}\leq m_\chi\leq1~{\rm TeV}$, the lower edge being that of the transfer functions of \citetalias{paperII}, which start at $5$~keV per injected particle.  The channel and the mass fix the injected spectrum and hence the relative power transferred to ionization, excitation, heating, and continuum photons.

The electromagnetic-decay parameters used here do not significantly perturb the overall DM density and hence do not require the tools in \CLASS to treat DM decaying into invisible relativistic or warm daughter particles \cite{Poulin:2016nat,Simon:2022ftd}. At each sampled cosmology, \CLASS therefore evolves the entire DM density specified by the sampled $\omega_{\rm cdm}$ as stable in the background and perturbation equations; any depletion of the DM due to decay is not  propagated to the background expansion or the growth of structure. This is consistent with existing constraints on decays into electromagnetically interacting particles, e.g.~from CMB anisotropies \cite{Poulin:2016anj,Slatyer:2016qyl}, which already require either $\tau_\chi \gg t_0$ or $f_\chi \ll 1$, so that the gravitational backreaction is small throughout the allowed region.

\subsection{Parameters and decay scans}
\label{sec:scans}

We sample the six $\Lambda$CDM parameters
\begin{equation}
 \left\{\omega_b,\omega_{\rm cdm},H_0,
 \ln(10^{10}A_s),n_s,\tau_{\rm reio}\right\}
\end{equation}
jointly with the decay parameters and the nuisance parameters of each likelihood.  Reionization follows the tanh parametrization of \CLASS, with $\tau_{\rm reio}$ free, and the same ionization history enters the Planck and FOSSIL predictions.  The Planck constraints are obtained by Markov-chain sampling with \textsc{MontePython}~3 \cite{Audren:2012wb,Brinckmann:2018cvx}; the Planck+FOSSIL forecasts combine the resulting Planck posterior with a Fisher-matrix treatment of the spectral-distortion likelihood (Sec.~\ref{sec:fishermethod}), which we validate against Markov chains of the full Planck+FOSSIL posterior in Appendix~\ref{app:fisher}.  The FOSSIL mock data (Sec.~\ref{sec:fossil}) are generated at the best-fit $\Lambda$CDM cosmology of the Planck 2018 likelihood described in Sec.~\ref{sec:planck}, obtained from our own analysis without exotic injection,
\begin{align}
 \{\omega_b,\omega_{\rm cdm},H_0\}&=\{0.022342,\,0.11993,\,67.84\},\nonumber\\
 \{\ln(10^{10}A_s),n_s,\tau_{\rm reio}\}&=\{3.0397,\,0.9675,\,0.0517\},
 \label{eq:fiducial}
\end{align}
with $H_0$ in ${\rm km\,s^{-1}\,Mpc^{-1}}$.\footnote{This is the maximum-likelihood point of our Planck 2018 $\Lambda$CDM chains; the corresponding posterior means and standard deviations are $\omega_b=0.02237\pm0.00015$, $\omega_{\rm cdm}=0.1197\pm0.0012$, $H_0=67.96\pm0.55$, $\ln(10^{10}A_s)=3.046\pm0.014$, $n_s=0.9676\pm0.0042$ and $\tau_{\rm reio}=0.0547\pm0.0075$.} 

We consider two decay analyses, which differ in the decay parameters held fixed: a lifetime scan in which all of the DM undergoes decay and the mass varies, and a decay fraction vs. lifetime scan at fixed mass in which the decaying species may be subdominant to the non-decaying component.

\paragraph{Lifetime scan at $f_\chi=1$.}  In the first analysis $f_\chi=1$ and we constrain the lifetime as a function of the mass, for both decay channels.  
For Planck+FOSSIL forecasts, we sample the decay rate $\Gamma_\chi=1/\tau_\chi$ linearly, with a flat prior on $\Gamma_\chi\in[10^{-30},10^{-23}]~{\rm s}^{-1}$, for a set of fixed mass points, and we quote the one-sided 95\% lower bound on the lifetime, i.e.~the 5\% quantile of the marginalized posterior of $\log_{10}\tau_\chi$. 
\footnote{A flat prior on $\log_{10}\tau_\chi$ would instead give lifetime bounds higher (i.e.~stronger) by $0.2$--$0.5$~dex. Since the likelihood becomes flat at long lifetimes, where the decay has no observable effect, these bounds also depend on the arbitrary upper edge of the prior (moving it from $10^{30}$ to $10^{32}$~s raises them by about $0.05$~dex), whereas the bounds obtained with a flat prior on $\Gamma_\chi$ do not.} 
For the $e^+e^-$ final state the mass grid has 30 values between 2 MeV and 1 TeV (see Sec.~\ref{sec:fishermethod} for details), while for decays to photons we use a grid of 49 masses between $10$~keV and $1$~TeV.

We prefer fixed masses to a two-dimensional scan over $\log_{10}m_\chi$ for two reasons.  First, the lifetime bound can vary substantially across the mass range: in the case of the $e^+e^-$ final state, the bound varies by two orders of magnitude across the mass range, so that a marginalized two-dimensional contour mixes the well-constrained MeV mass region with the weakly constrained edges of the mass prior.  Moreover, once the late-time $y$ monopole is marginalized over, the combination of $m_\chi$, $\tau_\chi$ and $y_{\rm late}$ (Sec.~\ref{sec:nuisance}) leaves a nearly flat direction in parameter space along which free-mass chains converge very slowly.  Since the gain from the spectral-distortion data depends strongly on the mass, the lifetime bound at fixed mass is the natural figure of merit: it can be compared directly between the Planck-only and Planck+FOSSIL analyses, and their difference isolates the information added by FOSSIL at each mass.  

However, we do use free-mass chains (with $\text{log}_{10} (m_\chi/\text{GeV})$ sampled over $[-2.99, 3]$ for decay to $e^+e^-$ and $[-5, 3]$ for decay to photons) to determine the Planck-only posterior at arbitrary masses, and to compare the anisotropy-only results (for decay to $e^+ e^-$) for different datasets as described in Appendix~\ref{app:datasets}. For the $e^+e^-$ final state, we verify that the mass-conditioned free-mass bounds agree with the fixed-mass ones within $0.1$~dex, based on six benchmark masses, $m_\chi\in\{2~{\rm MeV},7.2~{\rm MeV},100~{\rm MeV},1~{\rm GeV},100~{\rm GeV},1~{\rm TeV}\}$.

\paragraph{Fraction--lifetime scan at fixed mass.}  In the second analysis the mass is fixed and we constrain the decaying fraction $f_\chi$ as a function of the lifetime.  We use two benchmark masses: $m_\chi=7.2$~MeV, where the residual non-$y$ distortion is largest relative to the thermal $y$ signal and FOSSIL adds the most constraining power relative to Planck (Sec.~\ref{sec:high_z}), and $100$~GeV, where the low-energy continuum that sources the non-$y$ residual is small compared with the thermal $y$ signal and the anisotropies dominate.  Rather than sampling $\log_{10}f_\chi$ and $\log_{10}\tau_\chi$ jointly, we fix the lifetime on a grid, $\log_{10}(\tau_\chi/{\rm s})=6,7,\dots,26$, and bound $f_\chi$ separately at each grid point.  The reasons are the same as those given above for fixing the mass: the bound on $f_\chi$ varies by nearly eight orders of magnitude between $\tau_\chi=10^{14}$ and $10^{22}$~s, so that a marginalized two-dimensional contour would mix regions where the lifetime is well-constrained with regions where the posterior in $\log_{10}f_\chi$ is quite flat and takes a long time for the chain to explore.  At fixed mass and lifetime, in contrast, the decay signal in both the anisotropy spectra and the spectral distortion is proportional to $f_\chi$ over the allowed range, so that each Planck-only chain explores a single linear parameter; the same linearity justifies the Fisher treatment of the Planck+FOSSIL bounds described below.

The exclusion curve in the $(\tau_\chi,f_\chi)$ plane is simply determined by interpolating between these bounds.  
As we will show in Section~\ref{sec:fraction}, for $\tau_\chi\gg t_0$ the limit follows $f_\chi/\tau_\chi={\rm constant}$, and it reaches $f_\chi=1$ close to the lifetime bound of the first analysis.  
The grid spans the $\mu$ era ($\tau_\chi\lesssim10^{10}$--$10^{11}$~s), where electromagnetic decays are known to be constrained by spectral distortions alone \cite{Hu:1993gc,Poulin:2016anj,Chluba:2020oip}; the recombination and dark-ages range, where the anisotropy bound is strongest; and lifetimes much longer than $t_0$.  As in the first analysis, the Planck+FOSSIL bounds are Fisher forecasts (Sec.~\ref{sec:fishermethod}): at each lifetime we multiply the Planck-only posterior of $f_\chi$, marginalized over the $\Lambda$CDM parameters, by the FOSSIL Fisher likelihood, marginalized over the nuisance parameters of each configuration, and quote the 95\% upper limit on $f_\chi$.  For $\tau_\chi<10^{12}$~s the decays are essentially complete before recombination, leaving the ionization history unchanged, and we therefore do not use the Planck information; as discussed previously, the gravitational effect of the decaying component is expected to be negligible and is not included (Sec.~\ref{sec:model}).

Each Markov-chain analysis (the Planck constraints, the data-set comparison of Appendix~\ref{app:datasets} and the validation runs of Appendix~\ref{app:fisher}) runs six chains.  We consider the chains converged when the Gelman--Rubin statistic~\cite{Gelman:1992zz} satisfies $R-1<0.01$ for every sampled parameter after discarding the first 30\% of each chain as burn-in, and we check that the 95\% bound is stable to better than $0.05$~dex between the early and late halves of the chains and between the two groups of three chains.  For the chains that validate the fraction--lifetime forecast, in which $f_\chi$ is sampled at fixed $\tau_\chi$, the same criteria are applied to $f_\chi$ at each lifetime.  The Planck+FOSSIL validation chains of Appendix~\ref{app:fisher} converge much more slowly; for this analysis we use the looser criterion $R-1<0.05$ on the decay parameter after discarding the first half of each chain, so that their comparison with the forecast is indicative.

\subsection{CMB-anisotropy likelihood}
\label{sec:planck}

We use the Planck 2018 \texttt{plik\_lite} likelihood at $\ell\geq30$, together with the low-$\ell$ \texttt{Commander} $TT$ and \texttt{SimAll} $EE$ likelihoods and the lensing likelihood \cite{Planck:2019nip,Planck:2018lbu}.  The Planck-only chains evaluate these files with the official \texttt{clik} library, and the Planck+FOSSIL validation chains of Appendix~\ref{app:fisher} use \texttt{clipy}~\cite{clipy}, which is a Python-only version of \texttt{clik} that reproduces the \texttt{clik} log-likelihood to within $10^{-6}$.  The only nuisance parameter is the overall calibration $A_{\rm Planck}$, with a typical Gaussian prior $1\pm0.0025$. 
We adopt this setup as our baseline for two reasons: it is the most widely used public Planck release, which eases the comparison with earlier bounds, and the single nuisance parameter keeps the chains fast and the Planck part of the Fisher forecast of Sec.~\ref{sec:fishermethod} simple.  In Appendix~\ref{app:datasets} we compare our Planck-only constraints with those obtained with the full Planck 2018 likelihood, with the Planck PR4 (NPIPE) maps, and with their combination with SPT-3G, ACT DR6 and DESI data.  The full likelihood changes the bounds by at most $0.1$~dex; the PR4 maps alone tighten them by about $0.2$~dex, but adding the SPT-3G and ACT DR6 spectra and the DESI distances weakens them again, to values within $0.1$~dex of the Planck 2018 ones.  Since the most complete current combination of CMB and BAO data does not improve on Planck 2018, we take the latter as our default. 

\section{FOSSIL spectral-distortion mock}
\label{sec:fossil}

\subsection{Mock likelihood}
\label{sec:proxy}

We build a mock likelihood for the sky monopole measured by the FOSSIL baseline \cite{Coulon:2024fossil,FOSSIL:2026mis}.  No official FOSSIL likelihood is publicly available yet, so the mock relies on the sensitivity curve and the forecasts published by the collaboration in Ref.~\cite{FOSSIL:2026mis}.  
This curve has 130 channel centers between $50$ and $1985$~GHz, corresponding to the nominal coverage $50\leq\nu<2000$~GHz with the $15$~GHz resolution of the Fourier-transform spectrometer, and uncorrelated Gaussian noise on the sky monopole given by the FOSSIL sensitivity shown in Fig.~1 of Ref.~\cite{FOSSIL:2026mis}, which we take as the noise per $15$~GHz channel: this noise level is about $1~{\rm Jy\,sr^{-1}}$ ($10^{-26}~{\rm W\,m^{-2}\,Hz^{-1}\,sr^{-1}}$) between $50$ and $300$~GHz, and $0.5~{\rm Jy\,sr^{-1}}$ just above $300$~GHz, rising to $0.9~{\rm Jy\,sr^{-1}}$ at $2$~THz.\footnote{We read the curve off the published figure to about $5\%$; the resulting per-channel noise file is distributed with our analysis package.}  This diagonal likelihood of the monopole alone does not include the gain from spatial component separation, which the collaboration estimates at a factor of 3--5 improvement on sensitivity to $\mu$ \cite{FOSSIL:2026mis}, and the sky model described below is ours, not the collaboration's.  In Appendix~\ref{app:calib}, we show how the widths of the Gaussian foreground priors are calibrated so that the mock reproduces the $\mu$ and $y$ sensitivities published by the collaboration, and check the Fisher forecast of the lifetime bounds against the Markov-chain results.

\textsc{MontePython} \cite{Audren:2012wb,Brinckmann:2018cvx} already includes a mock spectral-distortion likelihood for a PIXIE-like spectrometer, introduced in Ref.~\cite{Lucca:2019rxf} and extended with foregrounds in Ref.~\cite{Schoneberg:2020foregrounds}.
Our mock likelihood adapts this for FOSSIL. 
The previous likelihood compares the \CLASS prediction of the sky spectrum in the channels of a given detector with a mock spectrum through a diagonal Gaussian likelihood, and marginalizes over a CMB-temperature shift, the late-time $y$ monopole and the foreground emission.  
We keep the sky model, i.e.~its foreground components, their parametrizations and their fiducial values, and change three ingredients: (i) the detector, with the FOSSIL channels and the per-channel noise described above, read from a file as the likelihood already allows, and the principal-component basis of the thermal residual $R$ of Eq.~\eqref{eq:green}, which \CLASS computes for these channels and this noise; (ii) the late-time $y$ monopole, to which we add its relativistic thermal-SZ correction with the electron temperature $kT_e$ as an additional nuisance parameter; and (iii) the widths of the Gaussian foreground priors, which define the configurations of Sec.~\ref{sec:nuisance}.
The diagonal Gaussian likelihood is
\begin{equation}
 -2\ln\mathcal{L}_{\rm SD}
 =\sum_i\frac{[I_{\nu_i}^{\rm mock}-I_{\nu_i}^{\rm th}]^2}
 {\sigma_{I,i}^2}.
 \label{eq:sd-likelihood}
\end{equation}
The mock spectrum is generated at the Planck best fit (i.e. using the parameters in Eq.~\eqref{eq:fiducial}) with no exotic injection. It thus contains (1) the standard $\Lambda$CDM distortion computed by \CLASS, which includes the $\mu$ distortion from the damping of primordial fluctuations and from adiabatic cooling, and the $y$ distortion from the post-recombination thermal history, (2) the non-$y$ residual of \citetalias{paperII} in the absence of energy injection computed using \DH and stored in \textsc{ExoCLASS-DH}, (3) the late-time $y$ contribution from low-redshift structure (which dominates that from reionization)  with relativistic correction and (4) all foregrounds included in Table~\ref{tab:nuisance}, evaluated at their fiducial values.
At each sampled point, $I_{\nu}^{\rm th}$ includes the same set of standard contributions, but now drawn from their prior distribution rather than simply evaluated at the fiducial value; $I_{\nu}^{\rm th}$ also includes the exotic distortion of Eq.~\eqref{eq:exotic-distortion}.  The exotic and standard distortions are computed as described in Sec.~\ref{sec:sd}.

\subsection{Foreground and late-time-$y$ modeling}
\label{sec:nuisance}

\begin{table*}[t]
    \caption{Nuisance parameters of our FOSSIL mock likelihood, their fiducial values and priors.  Every foreground parameter has a Gaussian prior centered on its fiducial value, of width $0.5\%$ of that value in the conservative configuration and $0.2\%$ in the optimistic one, chosen so that the two configurations reproduce the published $\mu$ and $y$ sensitivities to within $15\%$ (Sec.~\ref{sec:nuisance}); the futuristic-fg and perfect configurations hold the foregrounds and the temperature shift fixed, and the futuristic-$y$ and perfect ones hold $y_{\rm late}$ fixed.  The parametrization of each component is given in the text.}
    \label{tab:nuisance}
    \begin{ruledtabular}
    \begin{tabular}{llll}
    Component & Parameter & Fiducial & Prior \\
    \hline
    CMB temperature shift & $\Delta T/T_{\rm CMB}$ & 0 & Gaussian, $\sigma=2.2\times10^{-4}$ \cite{Fixsen:2009ug} \\
    Late-time Compton $y$ & $y_{\rm late}$ & $1.77\times10^{-6}$ & Gaussian, $\sigma=1.57\times10^{-6}$ \cite{Hill:2015tqa,Dolag:2015dta} \\
    Relativistic tSZ correction & $kT_e$ & $1.245$~keV & flat, $[0,20]$~keV \\
    Thermal dust & $A_D$, $\beta_D$, $T_D$ & $1.49\times10^6~{\rm Jy\,sr^{-1}}$, $1.53$, $21$~K & Gaussian, $0.5\%$ / $0.2\%$ \\
    Cosmic infrared background & $A_C$, $\beta_C$, $T_C$ & $4.10\times10^5~{\rm Jy\,sr^{-1}}$, $0.86$, $18.8$~K & Gaussian, $0.5\%$ / $0.2\%$ \\
    Synchrotron & $A_S$, $\alpha_S$, $\omega_S$ & $288~{\rm Jy\,sr^{-1}}$, $0.82$, $0.2$ & Gaussian, $0.5\%$ / $0.2\%$ \\
    Free--free & $T_{\rm ff}$, ${\rm EM}$ & $7000$~K, $15~{\rm pc\,cm^{-6}}$ & Gaussian, $0.5\%$ / $0.2\%$ \\
    Spinning dust & $A_{\rm AME}$, $\nu_p$ & $1485~{\rm Jy\,sr^{-1}}$, $19$~GHz & Gaussian, $0.5\%$ / $0.2\%$ \\
    Integrated CO & $A_{\rm CO}$ & 1 & Gaussian, $0.5\%$ / $0.2\%$ \\
    \end{tabular}
    \end{ruledtabular}
\end{table*}

The sky model of the mock likelihood is listed in Table~\ref{tab:nuisance}.  The foreground model follows Refs.~\cite{Abitbol:2017vwa,Schoneberg:2020foregrounds} and contains thermal dust, the cosmic infrared background (CIB), synchrotron, free--free and spinning-dust emission, and integrated CO line emission, with fiducial values motivated by the Planck foreground analyses \cite{Planck:2015bpv}.  Thermal dust and the CIB are modified blackbodies,
\begin{equation}
 \Delta I_\nu=A\left(\frac{\nu}{\nu_{\rm ref}}\right)^{\beta+3}\frac{e^{x_{\rm ref}}-1}{e^{x}-1},\qquad x=\frac{h\nu}{k_BT},
 \label{eq:mbb}
\end{equation}
with $\nu_{\rm ref}=545$~GHz, an amplitude $A$, a spectral index $\beta$, and a temperature $T$ for each of the two components; synchrotron is modeled as a curved power law,
\begin{equation}
 \Delta I_\nu=A_S\left(\frac{\nu_0}{\nu}\right)^{\alpha_S}\left[1+\frac{\omega_S}{2}\ln^2\frac{\nu}{\nu_0}\right],
 \label{eq:sync}
\end{equation}
with $\nu_0=100$~GHz; free--free emission is described by its emission measure ${\rm EM}$ and electron temperature $T_{\rm ff}$ as in Ref.~\cite{Planck:2015bpv}; spinning dust uses the Planck template shifted to a peak frequency $\nu_p$ and normalized at $22.8$~GHz; and the integrated CO lines use the template of Ref.~\cite{Abitbol:2017vwa}.\footnote{The dust and CIB amplitudes of the \textsc{MontePython} likelihood, which we use, differ by $10$--$18\%$ from Table~1 of Ref.~\cite{Abitbol:2017vwa}; since the data determine both amplitudes far better than their priors, rescaling either of them by $15\%$ changes $\sigma(\mu)$ and $\sigma(y)$ by less than $1\%$.}  

We assign Gaussian priors, centered on the fiducial values, to all foreground parameters.  Since our sky model (with 14 parameters, no zodiacal components and a single modified blackbody for the Galactic dust) is simpler than that of the FOSSIL collaboration, we do not attempt to reproduce their priors but choose the widths so that the mock reproduces the $\mu$ and $y$ sensitivities published in Ref.~\cite{FOSSIL:2026mis}; the CIB parameters are kept free, which leaves the CIB and the thermal dust nearly degenerate over the FOSSIL band \cite{Schoneberg:2020foregrounds}.  In our ``conservative" configuration, the prior on each of the 14 foreground parameters has a width of $0.5\%$ of its fiducial value; in the ``optimistic" configuration, the priors are narrowed to $0.2\%$.  Ref.~\cite{FOSSIL:2026mis} does not say whether their $\sigma(\mu)$ and $\sigma(y)$ come from separate fits, with the other distortion parameters fixed, or from a joint fit of $\mu$, $y$ and $kT_e$, and the results of the two choices differ by a factor of about $1.5$ once foregrounds are marginalized; the conservative configuration reproduces the published values in separate fits and the optimistic one in a joint fit, so that the two reproduce them to within $15\%$ under either convention (Appendix~\ref{app:calib}, Table~\ref{tab:fisher}).  These widths should not be read as the current uncertainty on the foreground monopole, which varies by a factor of several across the sky \cite{FOSSIL:2026mis}: the FOSSIL data determine the foreground amplitudes far better than any such prior, so that the widths instead primarily control the freedom in the spectral shapes, which is what limits the extraction of $\mu$, $y$ and the decay residual. We caution that a more in-depth foreground model could potentially change our results (since as we will demonstrate, this estimate of the foreground uncertainties leads to marked loss of sensitivity to energy injection across most of the mass range of interest). Our choices here are based primarily on not severely overshooting or undershooting the expected FOSSIL sensitivity for signal shapes that have been studied in greater depth (as discussed in Appendix~\ref{app:calib}), and should be regarded as a plausible first estimate rather than the final word on the subject.  
We also marginalize over a CMB-temperature shift with a Gaussian prior $\sigma(\Delta T/T_{\rm CMB})=2.2\times10^{-4}$ ($0.60$~mK), the current FIRAS calibration uncertainty \cite{Fixsen:2009ug}, as in Ref.~\cite{Lucca:2019rxf}.\footnote{For FOSSIL, the absolute thermometry of the internal blackbody reference, calibrated on the ground, is expected to limit the monopole temperature to $\Delta T_{\rm CMB}\simeq100~\mu{\rm K}$ \cite{FOSSIL:2026mis}, six times better than FIRAS.  However, in practice the choice between the two priors plays no role here: whenever the temperature shift is free, the FOSSIL spectrum determines $\Delta T/T_{\rm CMB}$ more than an order of magnitude more precisely than either prior.}  The late-time $y$ monopole is accompanied by its relativistic thermal-SZ correction, parametrized by the $y$-weighted electron temperature $kT_e$ through third order in $kT_e/m_ec^2$ as in Ref.~\cite{Abitbol:2017vwa}, with a flat prior on $kT_e$.

The dominant contribution to the late-time cosmological distortion is the mean Compton-$y$ monopole generated by reionization and structure formation \cite{Hill:2015tqa,Dolag:2015dta}.  The total signal is expected at the level of $y\sim10^{-6}$ and is dominated by low-redshift structure; reionization contributes a smaller, model-dependent component.  Because this component has the same spectral shape as the thermal $y$ from decays, the uncertainty on its amplitude directly affects the forecast.  We denote this nuisance amplitude by $y_{\rm late}$ below and assign it the Gaussian prior $y_{\rm late}=(1.77\pm1.57)\times10^{-6}$ of Refs.~\cite{Hill:2015tqa,Lucca:2019rxf}. 
Overall we consider five configurations of the foreground and $y_{\rm late}$ parameters:
\begin{enumerate}
    \item \emph{Conservative:} the 14 foreground parameters, the temperature shift, $y_{\rm late}$ and $kT_e$ are marginalized with the priors of Table~\ref{tab:nuisance}.

    \item \emph{Optimistic:} as above, with the priors on the 14 foreground parameters narrowed to $0.2\%$.

    \item \emph{Futuristic-fg:} all 14 foreground parameters and the temperature shift are held fixed at their fiducial values, and only $y_{\rm late}$ and $kT_e$ are marginalized.  This configuration is an upper limit on what the FOSSIL monopole can deliver once the foregrounds are known, and isolates the cost of the foreground marginalization in the conservative and optimistic configurations; fixing the foregrounds means that their spectral shapes are known perfectly, a much stronger assumption than knowing their amplitudes.

    \item \emph{Futuristic-$y$:} as the optimistic configuration, with $y_{\rm late}$ fixed to its fiducial value.  It measures how much of the FOSSIL sensitivity is lost to the degeneracy between the decay-induced heating and the astrophysical $y$ monopole, i.e.~what an external determination of $y_{\rm late}$ would bring.

    \item \emph{Perfect:} foregrounds, temperature shift and $y_{\rm late}$ all fixed; only the relativistic correction $kT_e$ remains free.\footnote{We have checked that further fixing this parameter only improves the bounds by at most 0.04 dex.}
    This is the noise-limited sensitivity of the mock.
\end{enumerate}
We also verified that replacing the Gaussian prior on $y_{\rm late}$ by an effectively uninformative one does not change the lifetime bounds appreciably. The FOSSIL data determine the total late-time $y$ distortion (including exotic contributions) to a few $\times 10^{-9}$ (Appendix~\ref{app:calib}), more than two orders of magnitude better than the prior width of $1.57\times10^{-6}$, but cannot break the degeneracy between the different contributions. The prior will thus only becomes important (for breaking the degeneracy) when its width is comparable to the exotic contribution to the late-time $y$ distortion; for models allowed by the Planck anisotropies this contribution is typically $10^{-8}$–$10^{-7}$, so the prior would matter only if $y_{\rm late}$ were known to $\sim10^{-7}$. The futuristic-$y$ configuration gives the limit of a perfectly known $y_{\rm late}$. 
The five labels refer to the treatment of the nuisance parameters only; all configurations use the sensitivity curve of Ref.~\cite{FOSSIL:2026mis}.

Finally, because the spectral data constrain only the sum of the late-time monopole and the thermal $y$ distortion $y_{\rm th}$ computed by \CLASS, we sample the total $y_{\rm tot}=y_{\rm late}+y_{\rm th}$ instead of $y_{\rm late}$, to break this degeneracy in the sampling, and recover $y_{\rm late}$ inside the likelihood, where its prior is applied.

\begin{figure*}[t]
    \centering
    \includegraphics[width=\textwidth]{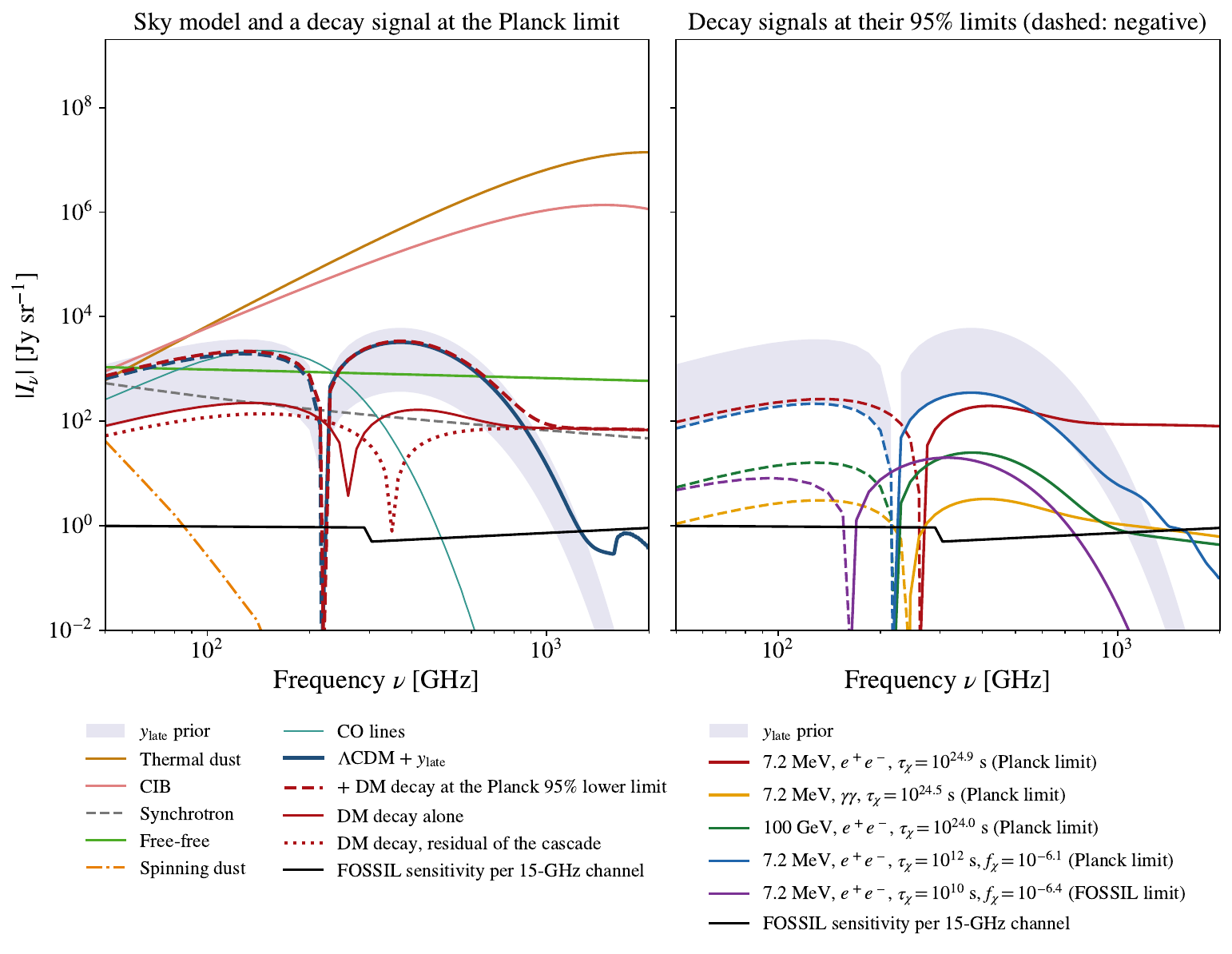}
    \caption{
        (\textit{Left}) Signal and foreground components in the FOSSIL mock likelihood.  The benchmark is the $\chi \rightarrow e^+ e^-$ with $m_\chi=7.2~{\rm MeV}$, $f_\chi=1$, and $\log_{10}(\tau_\chi/{\rm s})=24.9$, i.e. the Planck-only 95\% lower limit on the lifetime.  We show the magnitudes of the foreground components at their fiducial values, the Gaussian prior on $y_{\rm late}$ (shaded), and the standard cosmological spectrum plus the fiducial $y_{\rm late}$ monopole, before and after adding the decay signal, together with the decay signal alone (solid red) and the residual of the cascade (dotted), i.e.~ our novel non-thermal contribution.  The black line is the FOSSIL sensitivity per channel of Ref.~\cite{FOSSIL:2026mis} used in the mock.  
        (\textit{Right}) Decay-induced spectra for other channels, masses and lifetimes, each at its own Planck-only 95\% limit (see Sec.~\ref{sec:results}).
        For $\tau_\chi=10^{12}$ and $10^{10}$~s, we use the 95\% limit on $f_\chi$ of Sec.~\ref{sec:fraction}: the limit is from Planck alone at $10^{12}$~s, where Planck sets most of the bound, and from Planck+FOSSIL in the conservative configuration at $10^{10}$~s, where Planck has no constraining power.  In the right panel, and for the $\Lambda$CDM curve of the left panel, dashed segments represent negative values.  All decay spectra include the $1+z<4$ contribution of \citetalias{paperI}.
    }
    \label{fig:signal-vs-foregrounds}
\end{figure*}

Figure~\ref{fig:signal-vs-foregrounds} (left) illustrates the hierarchy of signals entering the likelihood.  For the example exotic signal, we choose the $\chi \rightarrow e^+ e^-$ channel with $m_\chi=7.2~{\rm MeV}$, $f_\chi=1$, and the Planck-only 95\% lower limit on the lifetime, $\log_{10}(\tau_\chi/{\rm s})=24.9$.  At this limit, the decay-induced distortion reaches about $10^2~{\rm Jy\,sr^{-1}}$ and exceeds the FOSSIL channel noise by up to two orders of magnitude over most of the band, but it lies beneath the dominant foreground emission by several orders of magnitude.  The forecast sensitivity therefore comes from the coherent spectral shape across channels, combined with the foreground and $y_{\rm late}$ priors, rather than from a channel-by-channel signal-to-noise threshold.  

The right panel of Fig.~\ref{fig:signal-vs-foregrounds} compares decay spectra of different channels, masses and lifetimes, each at the level that the data allow.  For $\tau_\chi\gg t_0$ (the three curves at their Planck limits) the spectrum is a $y$ distortion, degenerate with $y_{\rm late}$, plus the non-$y$ residual of the cascade, visible as the flat tail above $\sim700$~GHz.  
At the same lifetime, this tail is more than two orders of magnitude weaker for photons than for $e^+e^-$ at $7.2$~MeV, because the Universe is nearly transparent to the injected photons.
At their respective Planck limits, the $100$~GeV spectrum is about ten times weaker than the $7.2$~MeV one near the peak, and its non-$y$ tail about a hundred times weaker, although its lifetime limit is nearly an order of magnitude shorter: the $100$~GeV cascade deposits less of its energy into spectral distortion, and a smaller fraction of it into the residual.
Shorter lifetimes release the energy before recombination, where the injected energy is thermalized without a residual. 
At $\tau_\chi=10^{10}$~s, in the $\mu$ era, the spectrum takes the $\mu$ shape, which no late-time process mimics, so that FOSSIL alone sets the bound.
At $10^{12}$~s, which is long enough for dark matter to decay after the $\mu$--$y$ transition, the signal is a pure $y$ distortion, fully degenerate with $y_{\rm late}$, and Planck sets most of the bound.

\subsection{Fisher forecast of the Planck+FOSSIL bounds}
\label{sec:fishermethod}

We combine a Fisher-matrix treatment of the FOSSIL likelihood with the posterior of the real Planck data obtained from the chains, since the constraints from the two data sets are not expected to be correlated.  
Indeed, FOSSIL does not strongly constrain cosmology: at the sensitivity of the mock, the information carried by the standard $\Lambda$CDM distortion on the six cosmological parameters cannot compete with Planck, so the FOSSIL likelihood cannot shift the Planck posterior along the $\Lambda$CDM directions.

The decay amplitude is the only parameter that both data sets constrain, through the ionization history for Planck and through the spectral template for FOSSIL, and the combination reduces to the product of two one-dimensional likelihoods of that amplitude.  The Fisher matrix requires the derivative of the FOSSIL spectrum with respect to the decay parameter.  Since the injected power is proportional to $1/\tau_\chi$ for $\tau_\chi\gg t_0$ (see Eq.~\eqref{eq:decay-injection}), we use $A\equiv(10^{26}~{\rm s})/\tau_\chi$ as the decay parameter. The decay distortion is then linear in $A$, and its derivative around the fiducial point of the mock ($A=0$, no decay) is the finite difference $\Delta I_\nu^\chi$ of Eq.~\eqref{eq:exotic-distortion} computed at $\tau_\chi=10^{26}$~s ($A=1$) and $f_\chi=1$. We evaluate this difference using the fast \textsc{ExoCLASS-DH} interface of Sec.~\ref{sec:sd}, the same code as in the chains, at the 130 channels of the mock for each mass and each redshift coverage (Sec.~\ref{sec:coverage}). 
The linearity of the transfer functions was validated in \citetalias{paperII}. 

The Fisher matrix of the parameters $\theta_a\in\{A,\,{\rm nuisance\ parameters\ of\ the\ configuration}\}$ is
\begin{equation}
 F_{ab}=\sum_i\frac{1}{\sigma_{I,i}^2}\,\frac{\partial I^{\rm th}_{\nu_i}}{\partial\theta_a}\,\frac{\partial I^{\rm th}_{\nu_i}}{\partial\theta_b}+\frac{\delta_{ab}}{\sigma_a^2},
 \label{eq:fisher}
\end{equation}
where the sum runs over the channels of Eq.~\eqref{eq:sd-likelihood}, the derivatives of the sky model of Table~\ref{tab:nuisance} are evaluated at the fiducial values, and the last term carries the Gaussian priors of Table~\ref{tab:nuisance}, of width $\sigma_a$, on the foreground parameters, $\Delta T/T_{\rm CMB}$ and $y_{\rm late}$; $A$ and $kT_e$ carry no Gaussian prior, and parameters held fixed in a configuration are simply left out.  Marginalizing over the nuisance parameters gives $\sigma_A^2=(F^{-1})_{AA}$; since the mock contains no decay, the FOSSIL likelihood of the amplitude is $\exp(-A^2/2\sigma_A^2)$.  

We multiply the Planck-only posterior at the same mass by this likelihood, evaluated at $A=10^{26}~{\rm s}/\tau_\chi$, and quote the 95\% lower limit on the lifetime as the 5\% quantile of the product, the same statistic as for the Planck-only bound.  The cosmological parameters are held at the Planck best fit in the spectral-distortion Fisher matrix, so that the forecast neglects the coupling between the decay amplitude and the $\Lambda$CDM parameters through the standard distortion and through the ionization history (e.g.~because a perturbed value of $\omega_\text{cdm}$ would modify the DM decay signal).  This amounts to the assumption that FOSSIL does not improve the cosmological constraints over Planck, so that the combination improves only the decay bound. 
In principle, FOSSIL constrains $f_\chi\omega_{\rm cdm}/\tau_\chi$ and could inform limits on $\omega_{\rm cdm}$---the parameters $A_s$ and $n_s$ also affect the $\Lambda$CDM $\mu$-distortion. However, both effects are negligible, as Planck measures $\omega_{\rm cdm}$ to $\sim1\%$, and the $\Lambda$CDM $\mu\simeq2\times10^{-8}$ is barely above the FOSSIL sensitivity, $\sigma(\mu)\simeq1.5\times10^{-8}$, so this component carries no competitive information on $A_s,n_s$.

We confirm this explicitly in Appendix~\ref{app:fisher} by sampling the cosmology jointly. We test the Fisher analysis approximations by comparing the forecast with Markov chains of the full Planck+FOSSIL posterior for decays to $e^+e^-$ in the conservative configuration, at the six benchmark masses for the lifetime bound and at $7.2$~MeV and $100$~GeV for the fraction bound.  We expect the conservative configuration to be the least favourable case for these approximations: its wide foreground priors leave the posterior far from Gaussian along the dust--CIB degeneracy, whereas the narrower priors of the other configurations bring it closer to the Gaussian regime.  We make forecasts on a grid of masses spaced by $0.125$~dex between $2.4$~MeV and $1$~GeV and by $0.5$~dex between $1$~GeV and $1$~TeV, as well as all the benchmark masses of Sec.~\ref{sec:scans}, for a total of 30 masses.   At every grid mass, the Planck-only posterior is taken from the free-mass Planck 2018 chain of the corresponding decay channel (see Appendix~\ref{app:datasets}), using the two-dimensional kernel density estimate of the chain in the mass--lifetime plane computed with GetDist~\cite{Lewis:2019xzd}, with a Gaussian kernel of width 0.1 times the posterior standard deviation of each parameter (about $0.2$~dex in mass). At the six benchmark masses for decays to $e^+e^-$, the Planck-only bounds obtained in this way agree with those of the fixed-mass chains (Table~\ref{tab:fisher-bounds}) within $0.1$~dex. 

\subsection{Spectral-distortion redshift coverage}
\label{sec:coverage}

Our main results use the full spectral distortion, integrated down to $z=0$, which includes the contribution of energy deposited at $1+z<4$, computed with the cascade and propagation treatment developed in \citetalias{paperI}; the thermal distortion sourced by the heat released, which is purely of $y$ type at these redshifts; and the residual non-$y$ distortion of the cascade photons.  To isolate the impact of this post-reionization contribution, we repeat every forecast with the distortion integrated down to $1+z=4$ only, as in the standard \DH treatment and in the calculation of Ref.~\cite{Liu:2023nct}.  The CMB-anisotropy calculation is the same in both cases, and the mock and sampled spectra always use the same redshift coverage, so that the Planck-only posterior entering the forecast is unchanged and any displacement of the Planck+FOSSIL bounds isolates the low-redshift spectroscopic information.

\section{Results}
\label{sec:results}

\subsection{Lifetime bounds}
\label{sec:high_z}

\paragraph{Decays to $e^+e^-$.}

\begin{figure*}[t]
    \centering
    \includegraphics[width=\textwidth]{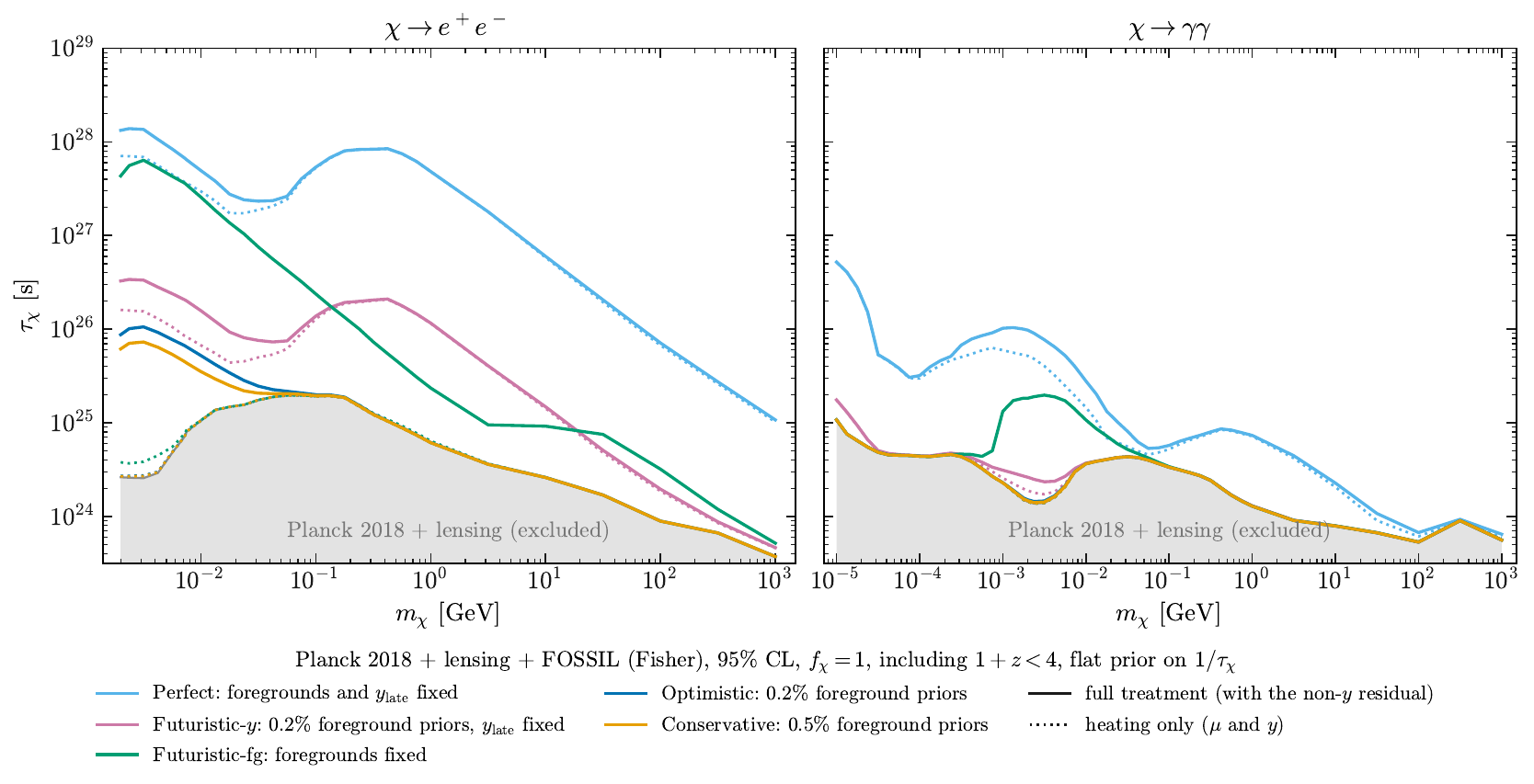}
    \caption{95\% lower bound on the lifetime at fixed mass (with $f_\chi=1$) as a function of the mass, for decays to $e^+e^-$ (left) and to two photons (right).  The grey region is the parameter space excluded by Planck 2018 + lensing alone (from MCMC chains described in App.~\ref{app:datasets}). The lines indicate the Planck+FOSSIL Fisher forecasts on the 30- and 49-mass grids, with the spectral distortion including the $1+z<4$ contribution, for the full treatment of the decay distortion (solid) and for the heating-only treatment (dotted), in which the decay produces only the $\mu$ and $y$ distortions of the deposited heat and no residual non-$y$ distortion.  The different colors represent the five configurations of Sec.~\ref{sec:nuisance}, conservative ($0.5\%$ foreground priors), optimistic ($0.2\%$), futuristic-$y$ ($0.2\%$, $y_{\rm late}$ fixed), futuristic-fg (foregrounds fixed) and perfect (foregrounds and $y_{\rm late}$ fixed).}
    \label{fig:heating-only}
\end{figure*}

\begin{figure*}[t]
    \centering
    \includegraphics[width=\textwidth]{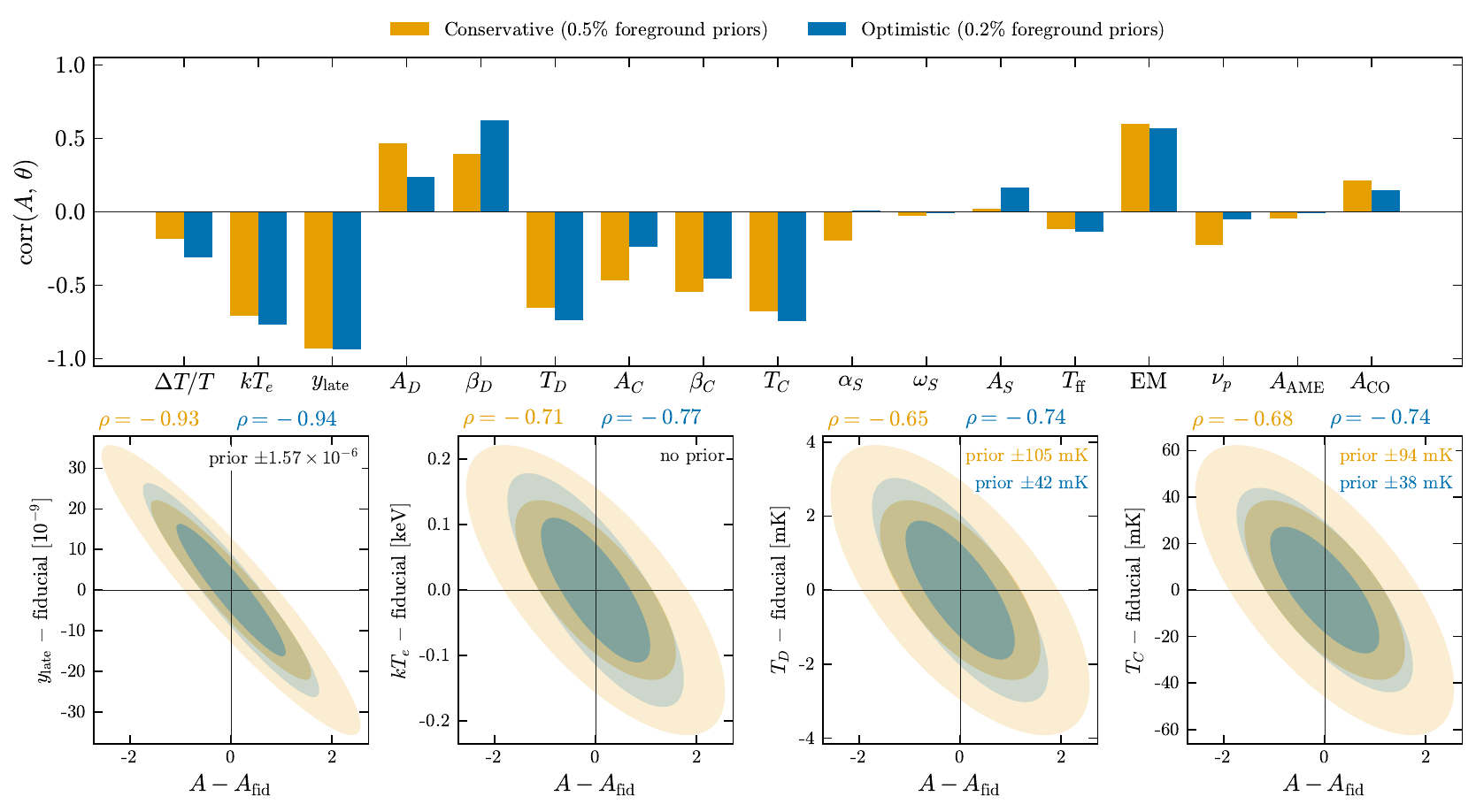}
    \caption{Degeneracies of the decay amplitude $A=10^{26}~{\rm s}/\tau_\chi$ with the nuisance parameters of the FOSSIL mock likelihood, from the Fisher matrix of Sec.~\ref{sec:fishermethod} for decays to $e^+e^-$ at $m_\chi=7.2$~MeV, $f_\chi=1$, with the distortion including $1+z<4$, in the conservative (orange) and optimistic (blue) configurations.  Top: correlation coefficient of $A$ with each nuisance parameter.  Bottom: 68\% and 95\% ellipses of $A$ with $y_{\rm late}$, $kT_e$ and the dust and CIB temperatures; the $1\sigma$ prior width of each parameter is quoted in its panel ($kT_e$ has no prior).
    }
    \label{fig:degeneracy}
\end{figure*}

\begin{figure*}[t]
    \centering
    \includegraphics[width=\textwidth]{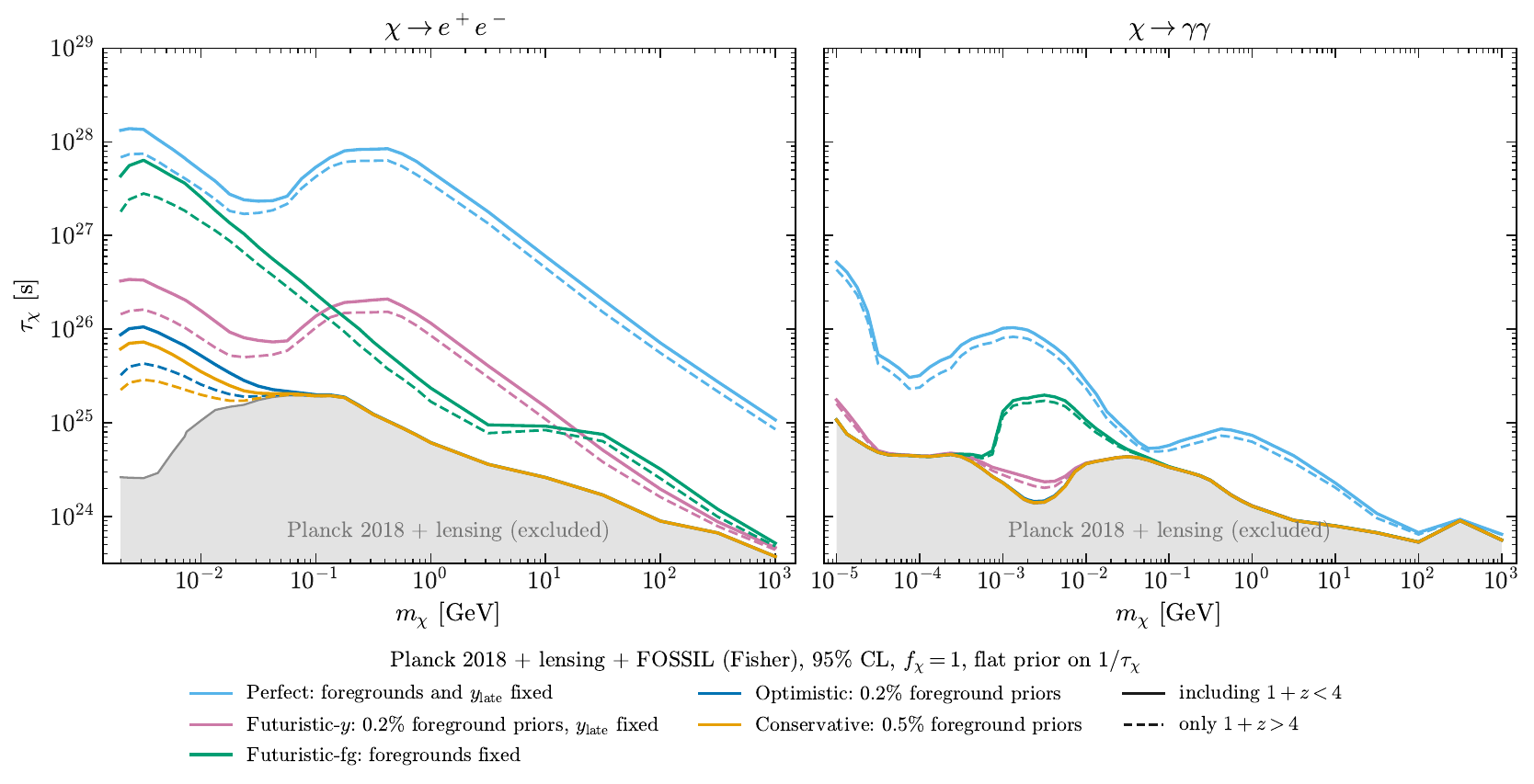}
    \caption{Similar to Fig.~\ref{fig:heating-only} for the full treatment, with the spectral distortion including the $1+z<4$ contribution of \citetalias{paperI} (solid) or integrated down to $1+z=4$ only (dashed).}
    \label{fig:mass-lifetime}
\end{figure*}

Figure~\ref{fig:heating-only} shows the bounds (solid lines), which are also listed in Table~\ref{tab:fisher-bounds} of Appendix~\ref{app:fishertable}.  The Planck-only bound (grey region; Table~\ref{tab:datasets}) lies between $\tau_\chi\simeq10^{23.7}$ and $10^{25.4}$~s and is strongest near $100$~MeV.  Adding the FOSSIL mock tightens these bounds in the MeV range and leaves them unchanged above $100$~MeV, except when the foregrounds are known.  In the conservative configuration the bound improves by $1.4$~dex at $2$~MeV and by $0.8$~dex at $7.2$~MeV; in the optimistic configuration, by $1.5$ and $0.9$~dex.  These gains peak between $2$ and $3$~MeV, decrease to $0.5$ and $0.7$~dex at $10$~MeV, and fall below $0.1$~dex above about $40$~MeV.  
Narrowing the foreground priors from $0.5\%$ to $0.2\%$ thus raises the bound by only $0.1$--$0.2$~dex, whereas fixing the foregrounds altogether changes the picture: in the futuristic-fg configuration the gain reaches $3.2$~dex at $2$~MeV and decreases with the mass, down to $0.1$~dex at $1$~TeV.
Hence, with foregrounds fixed, FOSSIL predominantly drives the limits, as can be seen from the large gains in constraining power compared to Planck alone.

This strong dependence of the constraints on knowledge of foregrounds is due to the non-$y$ residual of the decay being degenerate with sub-percent variations of the foreground spectra.
The dust, CIB and synchrotron parameters absorb the smooth part of the non-$y$ distortion even under $0.2\%$ priors, and  only knowledge of the foreground spectra at the level of the noise ($\sim1$~Jy\,sr$^{-1}$) releases the full information carried by the high-frequency tail. More specifically, we find that to reach the asymptotic limit where the foreground uncertainties are irrelevant, the spectral parameters for the dust and CIB need to be constrained at the level of $\sim 10^{-8}$, and the spectral parameters for the other foregrounds at the $\sim 10^{-4}$ level.

Figure~\ref{fig:degeneracy} shows the degeneracies directly in the Fisher posterior at $7.2$~MeV: besides an anticorrelation between the decay rate and $y_{\rm late}$ of $-0.93$ ($-0.94$ in the optimistic configuration), the decay amplitude is also anticorrelated at the level of $-0.65$ to $-0.77$ with the dust and CIB temperatures and with $kT_e$, the parameters that set the curvature of the spectrum above $500$~GHz where the tail lies, while the synchrotron, spinning-dust and CO parameters are nearly uncorrelated with it.  
Decays to photons give nearly identical correlations.  The lower panels also show why narrowing the priors improves the bounds by only a small amount: in both configurations the data determine the temperatures better than their priors, to $1$--$2$~mK for the dust and $20$--$26$~mK for the CIB against prior widths of $40$--$105$~mK, so that tightening the priors barely changes the degeneracy with the amplitude. We checked that fixing either temperature to its fiducial value would reduce the uncertainty on the amplitude by $\sim30\%$. The tighter priors act instead on the CIB amplitude and the faint low-frequency components, and the gain comes mostly from the free-free emission measure, which is limited by its prior and correlated with the amplitude ($\rho\simeq+0.6$).

The late-time $y$ monopole is the second limiting factor.  Fixing $y_{\rm late}$ in the optimistic configuration (futuristic-$y$) raises the bound by $0.4$--$1.3$~dex between $2$~MeV and $1$~GeV and by $0.3$ and $0.1$~dex at $100$~GeV and $1$~TeV, and the perfect configuration, in which both the foregrounds and $y_{\rm late}$ are known, reaches $\log_{10}(\tau_\chi/{\rm s})=27.4$--$28.1$ at all masses up to $1$~GeV, $25.9$ at $100$~GeV and about $25$ at $1$~TeV, i.e.~$1.4$--$3.7$~dex beyond Planck alone.  In these two configurations the bound has a minimum near $30$~MeV, $0.7$--$0.8$~dex below its value at $3$~MeV, which is also present (near $20$~MeV) in the heating-only treatment.  With $y_{\rm late}$ fixed the bound is set by the heating $y$ distortion, and the minimum follows that of the heat-deposition fraction $f_{\rm heat}$ of the transfer functions of \citetalias{paperII}. This sensitivity to the injection energy results from the fact that in this regime, the dominant energy-loss process for electrons transitions from heating, ionization, and excitation at low energies, to inverse Compton scattering at higher energies. Inverse Compton scattering converts the electron kinetic energy efficiently to photons, and the degree of subsequent heating is then determined by the efficiency with which those photons produce secondary electrons (typically by photoionization), which depends sensitively on the photon energy.

As long as $y_{\rm late}$ is marginalized, then improvements in limits over Planck alone are due almost entirely to the residual non-$y$ distortion, as can be seen by comparing the dotted lines to the solid lines in Fig.~\ref{fig:heating-only}.  In the heating-only treatment (dotted), in which the decay spectrum is a pure $y$ distortion, FOSSIL changes the Planck bound by less than $0.1$~dex at every mass in the configurations with marginalized foregrounds, and by at most $0.2$~dex ($4$~MeV) when they are fixed, because the decay-induced $y$ at the Planck limit is smaller than the uncertainty on $y_{\rm late}$ that remains after marginalization, so that the thermal $y$ signal is absorbed by the late-time monopole.  When $y_{\rm late}$ is fixed instead (futuristic-$y$ and perfect configurations), the heating-only bounds come within $0.4$~dex of the full limits at every mass: the heating $y$ is then itself constraining, and the role of the non-$y$ residual is precisely to break the degeneracy with the astrophysical $y$ monopole.  With $y_{\rm late}$ marginalized, the FOSSIL sensitivity to decays therefore comes from the high-frequency tail of the cascade-induced non-$y$ residual, which has no true counterpart in the Standard Model sky (although as discussed it is partially degenerate with foregrounds); its amplitude relative to the thermal $y$ signal is largest for MeV electrons, which explains the mass dependence of the gains.

\paragraph{Decays to photons.}  
The right panel of Fig.~\ref{fig:heating-only} shows the same forecast for decays to two photons.  The Planck-only bound decreases from $\log_{10}(\tau_\chi/{\rm s})\simeq25.0$ at $10$~keV to $23.8$ at $1$~TeV, with a local minimum near $2$~MeV, where the daughter photons lie in the window in which the Universe is most transparent to them.  In contrast with the $e^+e^-$ channel, FOSSIL does not improve on Planck when the foregrounds are marginalized: the gain is below $0.1$~dex at every mass in both the conservative and optimistic configurations.  Fixing the foregrounds (futuristic-fg) raises the bound by up to $1.2$~dex between $0.4$ and $40$~MeV, with a maximum near $2$~MeV, and leaves it unchanged elsewhere; fixing $y_{\rm late}$ instead (futuristic-$y$) gains at most $0.3$~dex, below $6$~MeV.  Only in the perfect configuration does FOSSIL improve on Planck over the whole mass range, by $0.8$--$1.8$~dex below $10$~MeV, $0.2$--$0.8$~dex between $0.1$ and $10$~GeV, and at most $0.1$~dex at $100$~GeV and $1$~TeV.  

The heating-only treatment gives the same picture: with $y_{\rm late}$ marginalized, there is no improvement over Planck alone, and in the perfect configuration it comes within $0.35$~dex of the full treatment.  This is not because the photon cascade favors heat over the non-$y$ residual, but because the Universe is nearly transparent to the injected photons at late times: at $1+z\simeq30$ they deposit only a few percent of their energy, compared to electrons which deposit most of their energy at the same redshift, so that at a given lifetime both the heating-sourced $y$ distortion and the residual non-$y$ distortion are two orders of magnitude weaker than for decays to $e^+e^-$ with the same lifetime, whereas the Planck bound, set by the energy deposited at $1+z\sim10^2$--$10^3$, is more similar.  The futuristic-fg gain is confined to $0.4$--$40$~MeV because only there do the injected photons Compton-scatter efficiently, the recoil electrons producing the residual non-$y$ distortion as in the $e^+e^-$ channel.  

\paragraph{Comparison to indirect detection limits.}
For dark matter with long lifetimes (i.e. with a significant abundance at the present-day), there also exist stringent limits from various indirect detection channels.
For example, there are numerous studies that set limits using photon line searches with X-ray and $\gamma$-ray observations~\cite{Arias:2012az,Horiuchi:2013noa,Ng:2019gch,Sicilian:2020glg,Foster:2021ngm,Foster:2022nva,Roach:2022lgo,Calore:2022pks},
as well as in optical frequencies~\cite{Leane:2026ezp}.
Note that the limits from these line searches cannot be directly compared to channels that yield broader spectra of photons, such as $\chi \rightarrow e^+ e^-$.
Constraints on injections of $e^+ e^-$ pairs using X-ray and $\gamma$-ray data have instead been studied in Refs.~\cite{Cirelli:2020bpc,Cirelli:2023tnx,DelaTorreLuque:2023cef,Essig:2013goa}.
There also exist constraints on this channel from measurements of charged cosmic rays~\cite{Boudaud:2016mos}.

Under our ``conservative" assumptions, the joint CMB anistropy-spectral distortion limits are weaker than the indirect detection constraints listed above, although the $e^+ e^-$ limits are comparable to the conservative bounds from Ref.~\cite{DelaTorreLuque:2023cef} near the $m_\chi = 2 m_e$ threshold.
With more optimistic assumptions on foreground uncertainties, our limits can improve to the point where they would be stronger than the indirect detection constraints across a large range of masses for $e^+ e^-$ injections and at the lowest masses for photon injections.
We note that indirect detection bounds typically have systematic uncertainties due to e.g.~choice of dark matter profile, and cosmic ray propagation uncertainties, that do not affect our cosmological bounds.

\subsection{Impact of the post-reionization contribution}
\label{sec:low_z}

The dashed lines of Fig.~\ref{fig:mass-lifetime} show the bounds obtained when the distortion is integrated down to $1+z=4$ only, i.e.~without the post-reionization contribution computed in \citetalias{paperI}, as in the standard \DH treatment and in earlier forecasts.   That contribution strengthens the Planck+FOSSIL bounds wherever FOSSIL adds information to Planck and leaves them unchanged elsewhere.  For $e^+e^-$ and marginalized foregrounds, the change is confined to the MeV masses at which FOSSIL improves on Planck, where it reaches nearly $0.5$~dex and provides about a third of the gain over Planck.  With the foregrounds or $y_{\rm late}$ fixed, it raises the bound by up to $0.4$~dex over the whole mass range, the effect decreasing towards the highest masses.  

These results agree with the magnitude of the post-reionization signal found in \citetalias{paperI}.  After reionization, the injected electrons lose most of their energy by inverse Compton scattering into photons that the ionized gas cannot absorb, so that only a small fraction of it is deposited as heat and the $1+z<4$ distortion is dominated by the non-$y$ residual, which $y_{\rm late}$ cannot absorb.  For $m_\chi\lesssim7.2$~MeV, at the anisotropy limit, this distortion is comparable to that produced at $4<1+z<3000$ \cite{paperI}: it roughly doubles the residual, which corresponds to the factor of $\sim2$~dex gain found here, whereas at higher masses the post-reionization component is subdominant and the gain is small.  

For decays to photons the contributions from $1+z < 4$ change the bounds by at most $0.15$~dex in the perfect configuration and $0.1$~dex in the others, as expected since the Universe is nearly transparent to the injected photons at these redshifts.
This is consistent with the result in Ref.~\cite{Liu:2023nct} that the low-redshift contribution is expected to be small for decay to photons.

\subsection{Fraction--lifetime bounds}
\label{sec:fraction}

\begin{figure*}[t]
    \centering
    \includegraphics[width=0.96\textwidth]{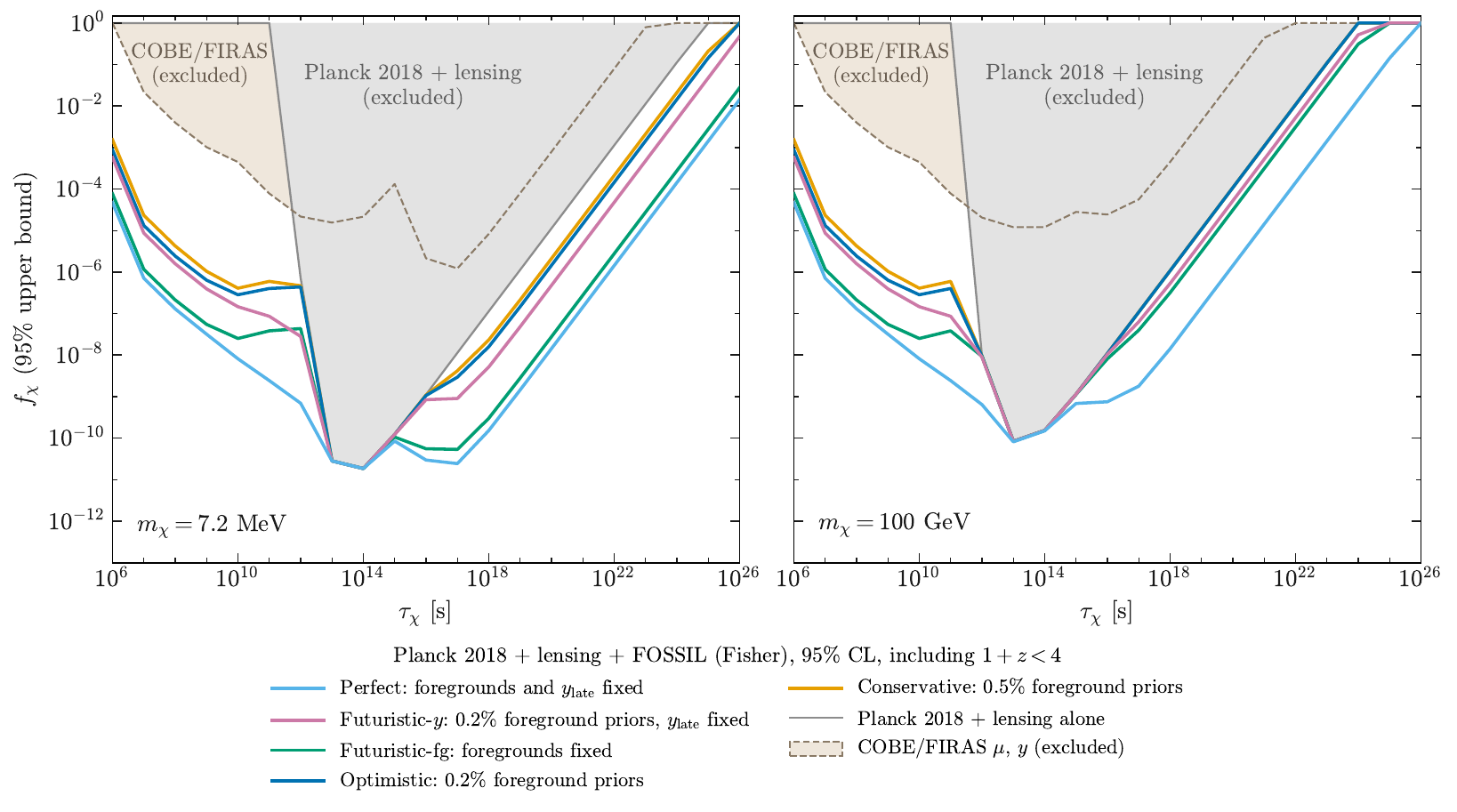}
    \caption{95\% upper bound on the decaying fraction $f_\chi$ as a function of the lifetime at $m_\chi=7.2$~MeV (left) and $100$~GeV (right), with the spectral distortion including contributions from $1+z<4$.  Planck 2018 + lensing alone: Markov chains at fixed lifetime (diamonds), interpolated between them and rescaled as $f_\chi\propto\tau_\chi$ above $10^{20}$~s; the anisotropies do not constrain $\tau_\chi<10^{12}$~s.  Planck+FOSSIL in the five configurations: the Planck-only posterior of $f_\chi$ from the chains multiplied by the FOSSIL Fisher likelihood, as in Sec.~\ref{sec:fishermethod}.  The COBE/FIRAS bounds $|\mu|\leq9\times10^{-5}$ and $|y|\leq1.5\times10^{-5}$ exclude the filled region.  The gravitational effect of the decaying component on the anisotropies, and the corresponding change of the expansion rate, are not included.}
    \label{fig:fraction-lifetime}
\end{figure*}

\begin{figure*}[t]
    \centering
    \includegraphics[width=\textwidth]{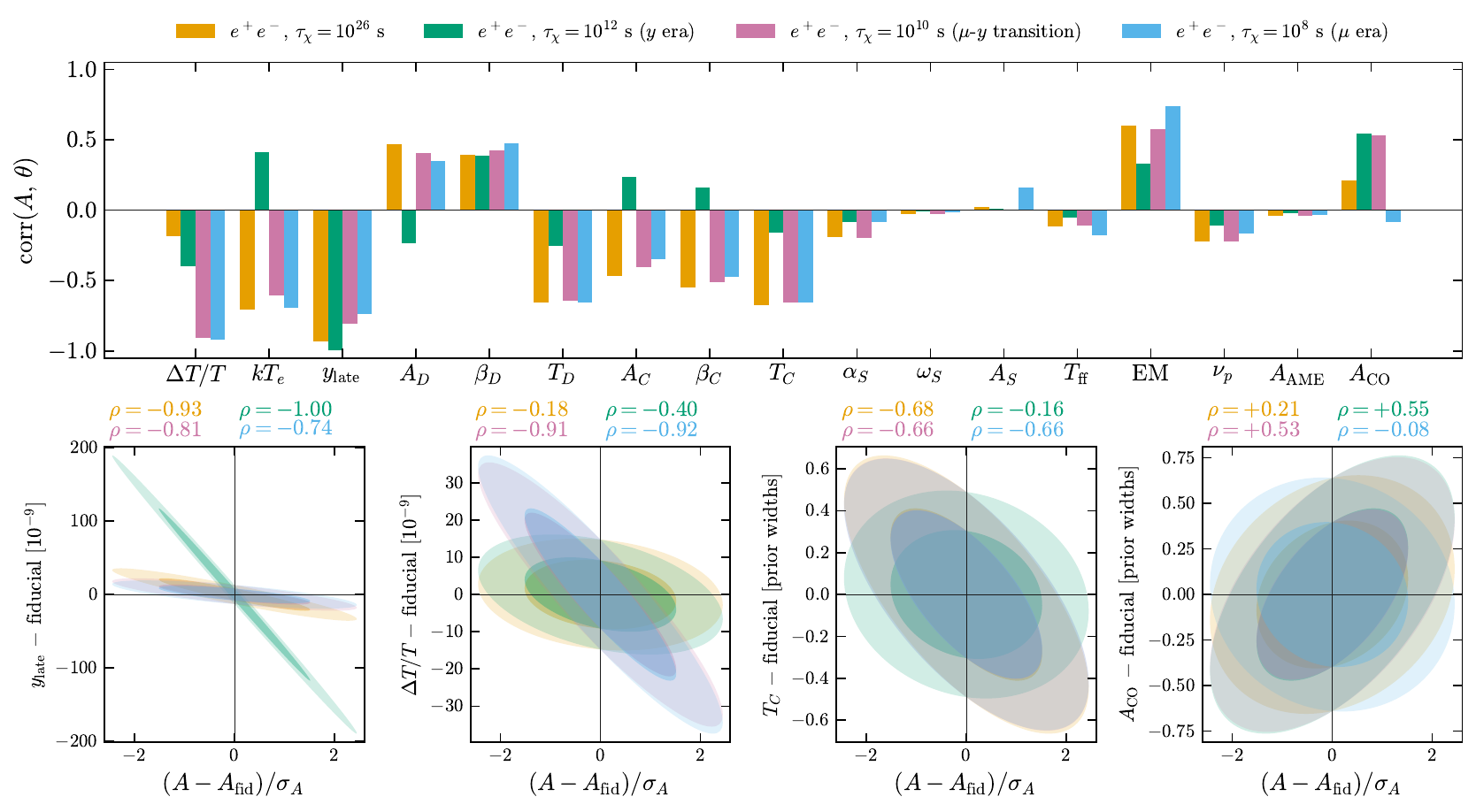}
    \caption{As Fig.~\ref{fig:degeneracy}, in the conservative configuration, for decays to $e^+e^-$ at $m_\chi=7.2$~MeV with $\tau_\chi=10^{26}$~s ($f_\chi=1$) and at short lifetimes, $\tau_\chi=10^{12}$, $10^{10}$ and $10^{8}$~s, for which the amplitude is the decaying fraction $f_\chi$.  Top: correlation coefficient of the amplitude with each nuisance parameter.  Bottom: 68\% and 95\% ellipses of the amplitude, in units of its marginalized uncertainty, with $y_{\rm late}$, the temperature shift, the CIB temperature and the CO amplitude, the last two in units of their prior width.  Decays to photons give correlations nearly identical to those of $e^+e^-$ at the same lifetime.}
    \label{fig:degeneracy-cases}
\end{figure*}

\paragraph{Decays to $e^+e^-$.}  Figure~\ref{fig:fraction-lifetime} shows the bounds on the decaying fraction at $m_\chi=7.2$~MeV and $100$~GeV, which fall into three regimes.  For $\tau_\chi\lesssim10^{11}$~s the energy is released before recombination and thermalized into $\mu$ and $y$, so that, as established in earlier work \cite{Chluba:2013pya,Lucca:2019rxf}, the anisotropies are insensitive and the spectral-distortion data alone set the bound, independently of the mass; FOSSIL would improve on COBE/FIRAS there by two to three orders of magnitude.  Between $10^{12}$ and $10^{15}$~s the anisotropies dominate, and FOSSIL contributes only near $10^{12}$~s, where the two regimes overlap.  The degeneracies that limit FOSSIL also change with the lifetime (as shown in Fig.~\ref{fig:degeneracy-cases}): a decay in the $\mu$ era, or at the $\mu$--$y$ transition, is degenerate mostly with the shift of the CMB temperature, whereas at $\tau_\chi\simeq10^{12}$~s the distortion is a pure $y$ without residual and is fully degenerate with $y_{\rm late}$.  At longer lifetimes, when $\tau$ is greater than the lifetime of the universe, all bounds scale as $f_\chi/\tau_\chi={\rm constant}$, and FOSSIL improves on Planck as was seen in the lifetime scan: at $7.2$~MeV already with marginalized foregrounds, at $100$~GeV only when they are fixed.

These regimes, with spectral distortions and anisotropies constraining separate ranges of lifetimes below and above $\sim10^{12}$~s, are similar to those found in earlier forecasts for a PIXIE-like spectrometer \cite{Lucca:2019rxf}, which improved on COBE/FIRAS at short lifetimes by up to two orders of magnitude.  The difference is at $\tau_\chi\gg t_0$: Ref.~\cite{Lucca:2019rxf} assumed on-the-spot deposition of the injected energy as heat, with no residual non-$y$ distortion, so that the distortion of long-lived decays was a pure $y$ signal; with the full cascade, FOSSIL improves on Planck also in this regime for MeV electrons.

\begin{figure*}[t]
    \centering
    \includegraphics[width=0.96\textwidth]{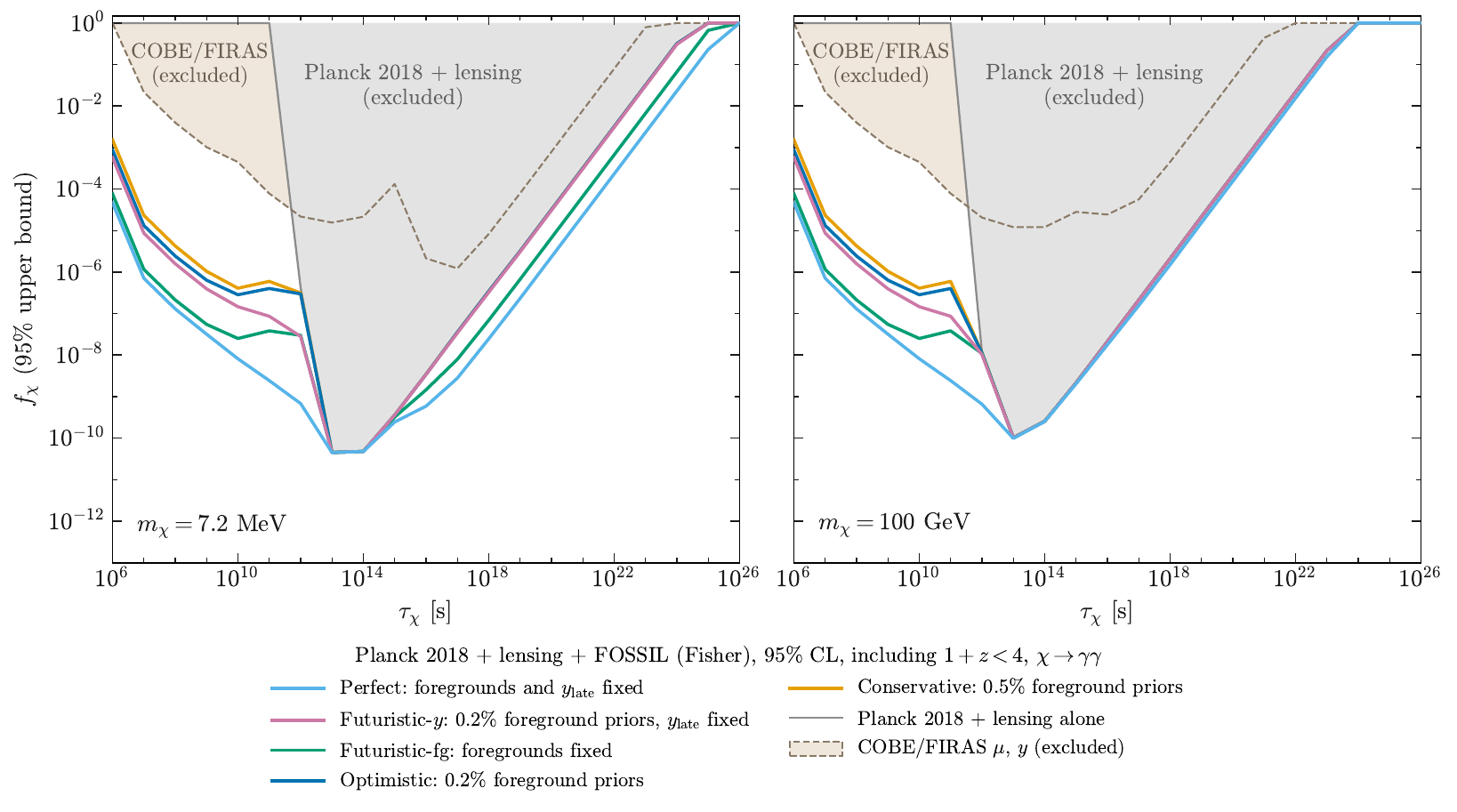}
    \caption{As Fig.~\ref{fig:fraction-lifetime}, for decays to two photons at $m_\chi=7.2$~MeV (left) and $100$~GeV (right).}
    \label{fig:fraction-lifetime-photon}
\end{figure*}

\paragraph{Decays to photons.}  Figure~\ref{fig:fraction-lifetime-photon} shows the fraction--lifetime bounds for decays to photons.  At short lifetimes the FOSSIL bounds coincide, as expected, with those of the $e^+e^-$ channel, since the injected energy is thermalized whatever its form (at early redshifts where we use CLASS's default treatment, this is true by construction as we deposit all energy into heating, independent of species).  At longer lifetimes the anisotropies dominate, and FOSSIL improves on Planck only when the foregrounds are fixed, by up to about one order of magnitude at $7.2$~MeV, as was the case in the lifetime scan.  
In this regime all bounds are weaker than for $e^+e^-$, because the Universe is partly transparent to the injected photons, and towards late times an increasingly smaller fraction of the photons' energy is deposited~\cite{Slatyer:2009yq}.

\clearpage %

\section{Conclusion}
\label{sec:conclusion}

This paper concludes a series of three that sets up a single framework to predict how exotic energy injection affects both the CMB anisotropies and the CMB spectrum.  \citetalias{paperI} extended the spectral-distortion calculation of \DH to the post-reionization era, $1+z<4$, where the prompt-cooling approximation no longer holds for part of the cascade.  \citetalias{paperII} coupled \DH to \CLASS in \textsc{ExoCLASS-DH}, with a full interface and a fast interface based on precomputed transfer functions that is suited to parameter inference.  Here we have used the fast interface to quantify what a future spectrometer such as FOSSIL would add to the Planck 2018 data, taking DM decaying to $e^+e^-$ or to two photons as representative examples.  The anisotropy constraints come from the real Planck data, and the FOSSIL mock likelihood, built from the published sensitivity, has foreground priors chosen to reproduce the published $\mu$ and $y$ uncertainties.  The Planck+FOSSIL bounds combine the Planck posterior with a Fisher treatment of the FOSSIL likelihood, which we validate against Markov chains.  Our main results are the following.
\begin{itemize}
    \item \emph{Decays to $e^+e^-$ with $f_\chi=1$.}  With the foregrounds marginalized, FOSSIL improves on the Planck lifetime bound only for MeV masses, by $1.4$~dex at $2$~MeV and $0.8$~dex at $7.2$~MeV in the conservative configuration; above about $40$~MeV the gain is below $0.1$~dex.

    \item \emph{The gain comes from the non-$y$ residual of the cascade.}  The $y$ distortion of the deposited heat is absorbed by the marginalization over the late-time $y$ monopole, and a treatment that keeps only the heating, as in earlier analyses, adds essentially nothing to Planck.  The residual is largest relative to the heating $y$ for MeV electrons, which sets the mass dependence of the gain.

    \item \emph{Foregrounds are the main limitation.}  The residual is degenerate with sub-percent changes of the dust and CIB spectra, mostly through their temperatures: narrowing the foreground priors from $0.5\%$ to $0.2\%$ brings only $0.1$--$0.2$~dex, whereas perfect knowledge of the foregrounds would allow a FOSSIL-like experiment to improve on Planck by up to $3$~dex at $m_\chi=2$~MeV.  With both the foregrounds and the late-time $y$ monopole known, FOSSIL would reach $\tau_\chi\sim10^{27.4}$--$10^{28.1}$~s for all masses up to $1$~GeV.

    \item \emph{Decays to photons.}  Our FOSSIL likelihood adds nothing to Planck unless the foregrounds are known (at most $0.1$~dex with marginalized foregrounds, up to $0.3$~dex with $y_{\rm late}$ known and $1.2$~dex with known foregrounds).  The Universe is nearly transparent to the injected photons at late times, so that both their heating and their residual distortion are far weaker than for $e^+e^-$ at the same lifetime, while the Planck-only bound, set at earlier times, is similar.

    \item \emph{Post-reionization contribution.}  Including the $1+z<4$ distortion of \citetalias{paperI} noticeably strengthens the Planck+FOSSIL bounds in most cases where the bound is not solely dominated by Planck. For MeV electrons, in particular, it raises the bound by nearly $0.5$~dex and provides about a third of the gain over Planck, in line with the size of the low-redshift distortion found in \citetalias{paperI}. For decay to photons the expected sensitivity gain over Planck is in any case small and the low-redshift effect is negligible, but there is a modest improvement from including the low-redshift contribution in idealized/futuristic scenarios where either the foregrounds or the conventional $y$ distortion are tightly constrained.

    \item \emph{Fraction--lifetime bounds.}  As known from earlier work \cite{Chluba:2013pya,Lucca:2019rxf}, decays with $\tau_\chi\lesssim10^{11}$~s are constrained by spectral distortions alone, where FOSSIL would improve on COBE/FIRAS by orders of magnitude, and the anisotropies dominate between $10^{12}$ and $10^{15}$~s.  For $\tau_\chi\gg t_0$, FOSSIL still improves on Planck for MeV electrons, a regime in which forecasts based on on-the-spot heating predicted no gain \cite{Lucca:2019rxf}.
\end{itemize}
These results clarify the impact of the framework developed in this series.
In realistic forecasts, the non-$y$ residual of the electromagnetic cascade is what allows a spectrometer like FOSSIL to improve on Planck for decays of long-lived particles: 
unless the $y$ distortion from reionization and structure formation are known essentially perfectly, the heating alone brings no new information. 
A complete and accurate prediction of this residual, down to the present epoch, is therefore essential to fully exploit future spectral-distortion data, and it is precisely what \textsc{ExoCLASS-DH} provides, jointly with the anisotropies and at a cost suited to parameter inference.  
  
The same framework applies without modification to other injection histories, such as dark-matter annihilation or the evaporation and accretion of primordial black holes, although the improvement on anisotropy bounds due to spectral distortion and the level of degeneracy with foregrounds may vary depending on the redshift- and energy-dependence of the injection. 
In addition, throughout this work we have focused on the average spectral distortion---in principle, the spectral distortion can vary across the sky, especially due to inhomogenities in energy injection at low-redshift.
We leave a detailed calculation of this anisotropic distortion as a direction for future study.
  
We have demonstrated that uncertainties in the foreground modeling can significantly reduce the projected sensitivity of a FOSSIL-like experiment to this residual signal in the case of DM decay, but we can now accurately and quickly forecast how this conclusion would change under a different foreground model or different properties for the instrument.

\section*{Acknowledgements}

We thank Julien Lavalle for his collaboration in the early stages of this work.
We also thank Bryce Cyr for valuable discussions regarding this work, and Junwu Huang for helpful comments. This research was supported by the MIT International Science and Technology Initiatives (MISTI) Global Seed Funds [MIT-France Fund].
W.Q. is supported by the Simons Society of Fellows through Grant No. SFI-MPS-SFJ-00006250.
V.P. is supported by funding from the European Research Council (ERC) under the European Union's HORIZON-ERC-2022 (grant agreement no.~101076865).  
V.P.\ acknowledges the European Union's Horizon Europe research and innovation programme under the Marie Sk\l odowska-Curie Staff Exchange grant agreement no.~101086085 -- ASYMMETRY.
TRS' work is supported by the Simons Foundation (Grant Number 929255, T.R.S) and by the U.S. Department of Energy, Office of Science, Office of High Energy Physics of U.S. Department of Energy under grant contract Number DE-SC0012567.  This research was  performed in part at the Aspen Center for Physics, which is supported by National Science Foundation grant PHY-2210452; TRS thanks the Center for their hospitality. 
During the initial stages of this work, TRS was supported in part by a Guggenheim Fellowship; the Edward, Frances, and Shirley B.~Daniels Fellowship of the Harvard Radcliffe Institute; and the Bershadsky Distinguished Fellowship of the Harvard Physics Department.
The authors acknowledge the use of Anthropic's Claude AI as a research-assistance tool for code development, plotting, data analysis, and text editing.  
The scientific ideas, analysis choices and interpretation of the results are those of the authors, who take full responsibility for correctness and understanding of the work presented.

\appendix

\section{Dependence of the anisotropy bounds on the CMB data set}
\label{app:datasets}

\begin{figure}[t]
    \centering
    \includegraphics[width=\columnwidth]{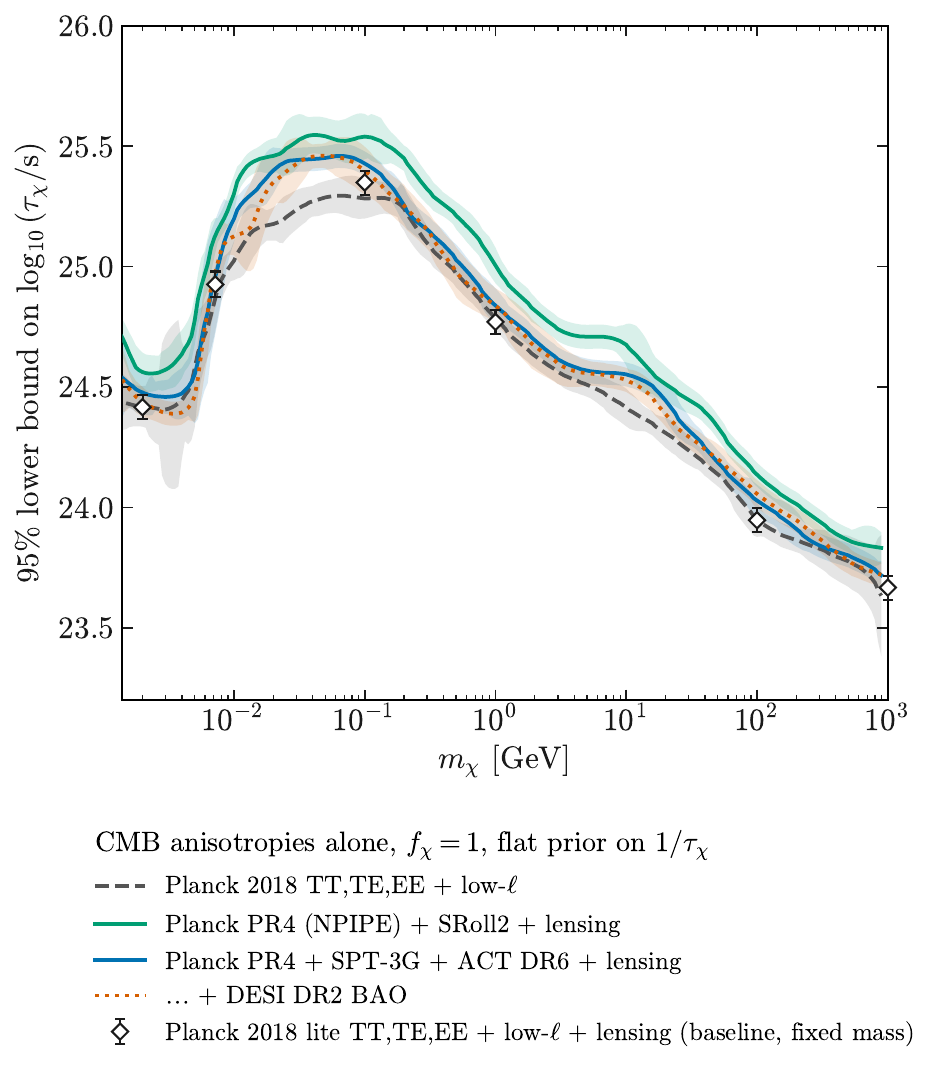}
    \caption{95\% lower bound on the lifetime from CMB anisotropies alone, for $f_\chi=1$ and decays to $e^+e^-$.  Curves: free-mass analyses, with the bound obtained using GetDist (Sec.~\ref{sec:fishermethod}); the bands show the chain-to-chain scatter of the bound.  Diamonds: the fixed-mass analyses with the baseline Planck 2018 likelihood of Sec.~\ref{sec:planck}.}
    \label{fig:datasets}
\end{figure}

\begin{table*}[t]
    \caption{95\% lower bounds on $\log_{10}(\tau_\chi/{\rm s})$ from CMB anisotropies alone, for $f_\chi=1$, at the six benchmark masses, with a flat prior on $\Gamma_\chi=1/\tau_\chi$.  The baseline row is the fixed-mass analysis of Sec.~\ref{sec:planck} (all six runs converged, $R-1\leq0.007$); the other rows are free-mass analyses evaluated with GetDist (Sec.~\ref{sec:fishermethod}). We estimate the statistical uncertainty on the bounds to be $\simeq0.1$~dex.}
    \label{tab:datasets}
    \begin{ruledtabular}
    \begin{tabular}{lcccccc}
    Data set & $2$~MeV & $7.2$~MeV & $100$~MeV & $1$~GeV & $100$~GeV & $1$~TeV \\
    \hline
    Planck 2018 lite + low-$\ell$ + lensing (baseline, fixed mass) & 24.42 & 24.93 & 25.35 & 24.77 & 23.95 & 23.67 \\
    Planck 2018 full + low-$\ell$, no lensing & 24.42 & 24.85 & 25.28 & 24.79 & 23.95 & 23.57 \\
    Planck PR4 (NPIPE) + SRoll2 + lensing & 24.56 & 25.12 & 25.54 & 25.00 & 24.14 & 23.83 \\
    Planck PR4 + SPT-3G + ACT DR6 + lensing & 24.48 & 24.94 & 25.43 & 24.84 & 24.03 & 23.70 \\
    $\ldots$ + DESI DR2 BAO & 24.44 & 24.96 & 25.40 & 24.84 & 24.06 & 23.71 \\
    \end{tabular}
    \end{ruledtabular}
\end{table*}

The Planck-only bounds of Sec.~\ref{sec:results} rest on the Planck 2018 likelihood described in Sec.~\ref{sec:planck}.  Since several reprocessings and extensions of the Planck data are available, we have repeated the anisotropy-only analysis of the $f_\chi=1$ case with four alternative data sets:
\begin{itemize}
    \item the full (non-lite) Planck 2018 $TT$, $TE$, $EE$ likelihood with its 21 foreground and calibration nuisance parameters, the low-$\ell$ temperature and polarization likelihoods, and no lensing reconstruction \cite{Planck:2019nip};
    \item the Planck PR4 (NPIPE) maps \cite{Planck:2020olo} through the \texttt{CamSpec} $TT$, $TE$, $EE$ likelihood \cite{Rosenberg:2022sdy}, the \texttt{SRoll2} low-$\ell$ $EE$ likelihood \cite{Delouis:2019bub,Pagano:2019tci}, the \texttt{Commander} low-$\ell$ $TT$ likelihood and the PR3 lensing likelihood;
    \item the Planck PR4 \texttt{CamSpec} spectra and the low-$\ell$ likelihoods of the previous item, supplemented by the SPT-3G D1 \cite{SPT-3G:2025bzu} and ACT DR6 \cite{ACT:2025fju,ACT:2025tim} temperature and polarization spectra (foreground-marginalized \texttt{candl} likelihoods \cite{Balkenhol:2024sbg}), with the ACT DR6 \cite{ACT:2023kun} and SPT-3G \cite{SPT-3G:2023mbx} lensing reconstructions in place of the Planck one;
    \item the same with the DESI DR2 baryon-acoustic-oscillation distances \cite{DESI:2025zgx}.
\end{itemize}
These analyses sample $\log_{10}(m_\chi/\text{GeV})$ on $[-2.99,3]$ together with the decay rate $\Gamma_\chi$ (linearly), the $\Lambda$CDM parameters and the nuisance parameters of each likelihood.  Figure~\ref{fig:datasets} and Table~\ref{tab:datasets} give the resulting 95\% lower bounds on the lifetime as a function of mass, together with the fixed-mass bounds of the baseline analysis.  At the six benchmark masses the fixed-mass bounds and the mass-conditioned free-mass bounds agree within $0.1$~dex (Sec.~\ref{sec:fishermethod}), which justifies the fixed-mass strategy of Sec.~\ref{sec:scans}. 

The bounds depend on the data set at the level of $\pm0.2$~dex.  The NPIPE maps with the \texttt{SRoll2} low-$\ell$ polarization strengthen the bound by about $0.2$~dex over the whole mass range; this follows from the lower noise of the PR4 maps and from the tighter determination of $\tau_{\rm reio}$ by \texttt{SRoll2}, which reduces the degeneracy between a delayed injection of ionizing energy and the reionization optical depth.  Adding the SPT-3G and ACT DR6 spectra does not tighten the bound: the combination is weaker than PR4 alone by $0.1$--$0.2$~dex at every mass, and within $0.1$~dex of the baseline, as the preference of the ground-based spectra for a slightly larger $n_s$ and smaller $\omega_{\rm cdm}$ \cite{ACT:2025fju,SPT-3G:2025bzu} shifts the $\Lambda$CDM parameters that are most degenerate with the injection.  The DESI distances change the bounds by less than $0.1$~dex.  We conclude that the choice of the Planck 2018 likelihood as the baseline is representative of the current CMB constraining power, with a $\pm0.2$~dex systematic spread between data sets that is small compared with the gains expected from FOSSIL in the MeV range (Sec.~\ref{sec:results}).

\section{Calibration of the FOSSIL mock likelihood}
\label{app:calib}

\begin{table*}[t]
    \caption{Fisher-matrix forecasts of the distortion parameters obtained with the sky model, channels, noise and priors of the mock likelihood (Sec.~\ref{sec:fossil}, Table~\ref{tab:nuisance}), with $\mu$ added as a free amplitude.  We quote $1\sigma$ uncertainties, either from a joint fit of $\mu$, $y_{\rm late}$ and $kT_e$ or from separate fits in which $\mu$ is constrained with $y_{\rm late}$ and $kT_e$ held fixed and vice versa; the temperature shift is marginalized in both cases.  In the decay analysis $\mu$ is predicted, not fitted, so the separate-fit $\sigma(y)$ and $\sigma(kT_e)$ are the relevant ones.  The last two rows are the collaboration's forecasts quoted in Ref.~\cite{FOSSIL:2026mis}, from the monopole alone and with spatial information; the prior widths of our conservative and optimistic configurations are chosen to bracket them, the conservative one matching in separate fits and the optimistic one in a joint fit, since the convention of Ref.~\cite{FOSSIL:2026mis} is not stated (Sec.~\ref{sec:nuisance}).}
    \label{tab:fisher}
    \begin{ruledtabular}
    \begin{tabular}{llccc}
    Foregrounds & Fit & $\sigma(\mu)$ & $\sigma(y)$ & $\sigma(kT_e)$ [keV] \\
    \hline
    fixed & joint & $2.9\times10^{-9}$ & $1.9\times10^{-10}$ & $3.8\times10^{-3}$ \\
     & separate & $1.4\times10^{-9}$ & $1.0\times10^{-10}$ & $3.4\times10^{-3}$ \\
    conservative ($0.5\%$, CIB free) & joint & $2.6\times10^{-8}$ & $7.8\times10^{-9}$ & $8.9\times10^{-2}$ \\
     & separate & $1.6\times10^{-8}$ & $5.3\times10^{-9}$ & $6.4\times10^{-2}$ \\
    optimistic ($0.2\%$, CIB free) & joint & $1.5\times10^{-8}$ & $5.7\times10^{-9}$ & $6.8\times10^{-2}$ \\
     & separate & $9.3\times10^{-9}$ & $3.7\times10^{-9}$ & $4.7\times10^{-2}$ \\
    \hline
    collaboration \cite{FOSSIL:2026mis} & monopole only & $1.5\times10^{-8}$ & $\sim5\times10^{-9}$ & $\sim8\times10^{-3}$ \\
     & with spatial information & $\sim5\times10^{-9}$ & -- & -- \\
    \end{tabular}
    \end{ruledtabular}
\end{table*}

The Planck+FOSSIL forecasts of this paper rest on the mock likelihood of Sec.~\ref{sec:fossil} and on the Fisher method of Sec.~\ref{sec:fishermethod}.  This appendix calibrates the likelihood against the published FOSSIL $\mu$ and $y$ sensitivities; Appendix~\ref{app:fisher} validates the Fisher forecast of the lifetime bounds against Markov chains of the full posterior.  To compare the mock with the published sensitivities, we have computed Fisher-matrix forecasts for the classical distortion parameters with exactly the same sky model, channels, noise and priors, adding the $\mu$ amplitude as a free parameter (in the decay analysis $\mu$ is predicted by \CLASS, not sampled).  The results are collected in Table~\ref{tab:fisher}.

Table~\ref{tab:fisher} quotes the uncertainties for a joint fit of $\mu$, $y_{\rm late}$ and $kT_e$ and for separate fits in which the other distortion parameters are held fixed.  Both conventions are used in the literature (compare, e.g., the ``no $\mu$'' columns of Table~4 of Ref.~\cite{Abitbol:2017vwa}), and they differ by a factor of about $1.5$ once foregrounds are included, because the $\mu$ spectrum is partly degenerate with the combination of $y_{\rm late}$, $kT_e$ and the low-frequency foregrounds.  With the foregrounds fixed, the mock gives $\sigma(\mu)=2.9\times10^{-9}$, $\sigma(y)=1.9\times10^{-10}$ and $\sigma(kT_e)=3.8\times10^{-3}$~keV in a joint fit.  With the foregrounds marginalized, we keep the CIB free and narrow all the foreground priors together until the mock reproduces both sensitivities that the collaboration quotes for the monopole alone, $\sigma(\mu)\simeq1.5\times10^{-8}$ and $\sigma(y)\sim5\times10^{-9}$ \cite{FOSSIL:2026mis}.  Fixing the CIB parameters instead makes $y$ five to fifteen times too well determined at any prior width, and narrowing the CIB priors alone barely changes $\sigma(\mu)$ and $\sigma(y)$.  Since Ref.~\cite{FOSSIL:2026mis} does not say whether its numbers come from separate or joint fits, and the joint fit is about $1.5$ times weaker at every prior width, the required width depends on the convention.  In separate fits, a width of $0.5\%$ gives $\sigma(\mu)=1.6\times10^{-8}$ and $\sigma(y)=5.3\times10^{-9}$, within $10\%$ of the published values (our conservative configuration), and $0.2\%$ gives $\sigma(\mu)=9.3\times10^{-9}$.  In the joint fit, $0.2\%$ gives $\sigma(\mu)=1.5\times10^{-8}$ and $\sigma(y)=5.7\times10^{-9}$, within $13\%$ of the published values (our optimistic configuration).  The conservative and optimistic configurations thus reproduce the published monopole sensitivities to within $15\%$ under either convention.  For the decay analysis the separate-fit convention is the relevant one for $\mu$, which is predicted rather than fitted, while $y_{\rm late}$ and $kT_e$ are always marginalized.  The relativistic temperature is not reproduced under either convention: our $\sigma(kT_e)$ is six to eight times larger than the collaboration's $8\times10^{-3}$~keV in separate fits ($0.047$ and $0.064$~keV in the optimistic and conservative configurations) and eight to eleven times larger in the joint fit ($0.068$ and $0.089$~keV), whereas our mock reaches $3.4\times10^{-3}$~keV without foregrounds: in our sky model the dust and CIB spectral parameters mimic the high-frequency shape of the relativistic correction, while the collaboration's model constrains them further through its fixed internal parameters and spatial information.  To quantify the impact on the decay bounds, we have added to the Fisher matrix a Gaussian prior $\sigma(kT_e)=8\times10^{-3}$~keV, i.e.~assumed that $kT_e$ is known as well as in Ref.~\cite{FOSSIL:2026mis}.  Since adding information can only tighten the bounds, this measures how conservative our forecasts are in this respect.  With the distortion including $1+z<4$, the lifetime bound improves by $0.15$~dex in the conservative configuration and by $0.2$~dex in the optimistic one below $15$~MeV, where most of the FOSSIL gain lies, by less than $0.1$~dex between $40$ and $150$~MeV, and by about $0.1$~dex between $0.3$ and $1$~GeV, where the forecast lies just above the Planck bound and the decay amplitude is strongly correlated with $kT_e$.  In the futuristic-$y$ configuration, where $kT_e$ is the main remaining nuisance parameter degenerate with the non-$y$ residual of the decay, the gain is $0.3$--$0.6$~dex at every mass; in the futuristic-fg configuration it is below $0.02$~dex up to $100$~MeV and reaches $0.2$~dex between $0.4$ and $3$~GeV; in the perfect configuration, where the mock already determines $kT_e$ to $3.4\times10^{-3}$~keV, it is negligible.  Our treatment of $kT_e$ therefore makes the forecasts conservative, by at most $0.6$~dex.  We also note that the prior on $y_{\rm late}$ plays no role in these forecasts, since $\sigma(y)\ll1.57\times10^{-6}$.

\section{Validation of the Fisher forecast}
\label{app:fisher}

\begin{figure}[t]
    \centering
    \includegraphics[width=\columnwidth]{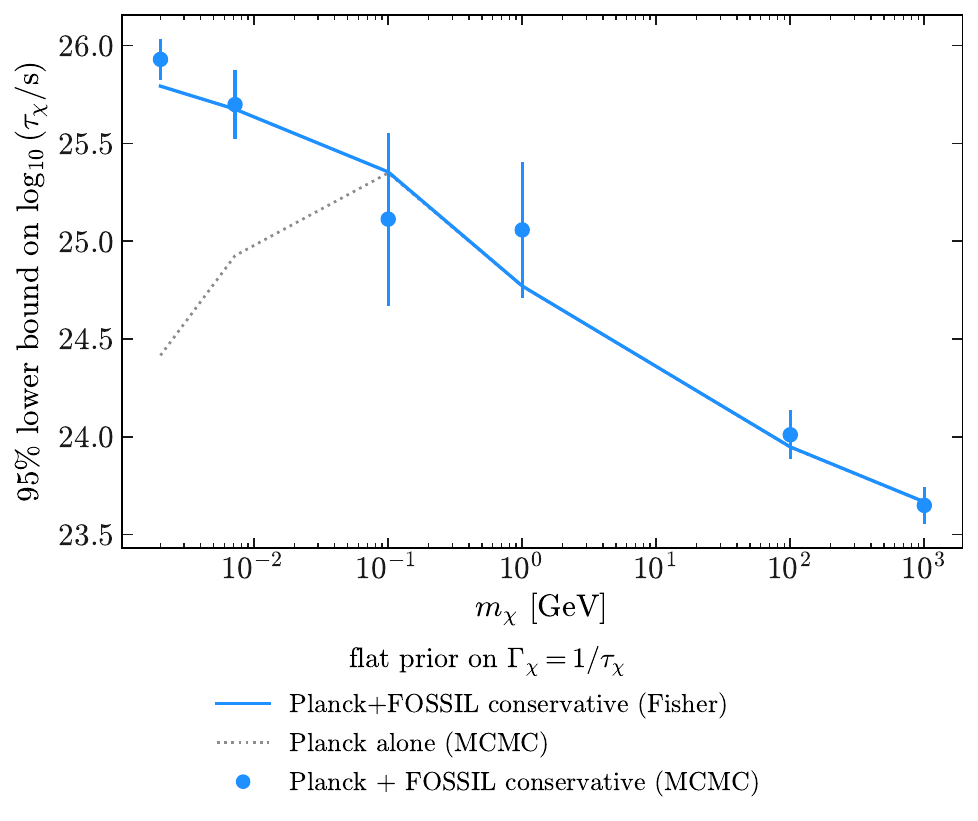}
    \caption{Fisher forecast (lines) of the 95\% lower bound on the lifetime at fixed mass ($f_\chi=1$, distortion including $1+z<4$) in the five configurations of Sec.~\ref{sec:nuisance}, compared with Markov-chain bounds in the conservative configuration (circles; error bars: change of the bound between the two halves of the chains and between two groups of chains; only the chains at $100$~GeV and $1$~TeV have $R-1<0.05$ on the decay parameter).  Dotted: Planck alone (chains).  All bounds use a flat prior on $\Gamma_\chi=1/\tau_\chi$.}
    \label{fig:fisher-lifetime}
\end{figure}

We validate the Fisher forecast of Sec.~\ref{sec:fishermethod} for the lifetime bound at fixed mass by comparing it with Markov chains of the full Planck+FOSSIL posterior, in which the cosmological, decay and nuisance parameters are sampled jointly with the likelihood code used for the mock.  The chains test at once the linearization of the decay template and the neglect of the coupling between the decay amplitude and the cosmological parameters, in the Fisher analysis. We run them in the conservative configuration, the most demanding of those with marginalized foregrounds: it has the widest priors, along which the posterior is closest to prior-dominated in the dust--CIB direction, so that the linearization is tested where it is least accurate.  The optimistic configuration has narrower priors and is closer to the Gaussian regime.  We have not run chains for decays to photons or for the other configurations, for which we expect the forecast to be at least as accurate.  The chains sample the full Planck+FOSSIL posterior at the six benchmark masses for both redshift coverages, with the convergence criteria of Sec.~\ref{sec:scans}, together with the corresponding heating-only control runs, which test the forecast in the regime where the bound is set by the $y_{\rm late}$ prior.

Figure~\ref{fig:fisher-lifetime} shows the comparison.  At the six benchmark masses the chains agree with the Fisher forecast within their errors. However, the chains with marginalized foregrounds converge slowly, since their posterior is nearly flat along the dust--CIB degeneracy.  This is the practical reason for forecasting with the Fisher method.

\begin{figure*}[t]
    \centering
    \includegraphics[width=\textwidth]{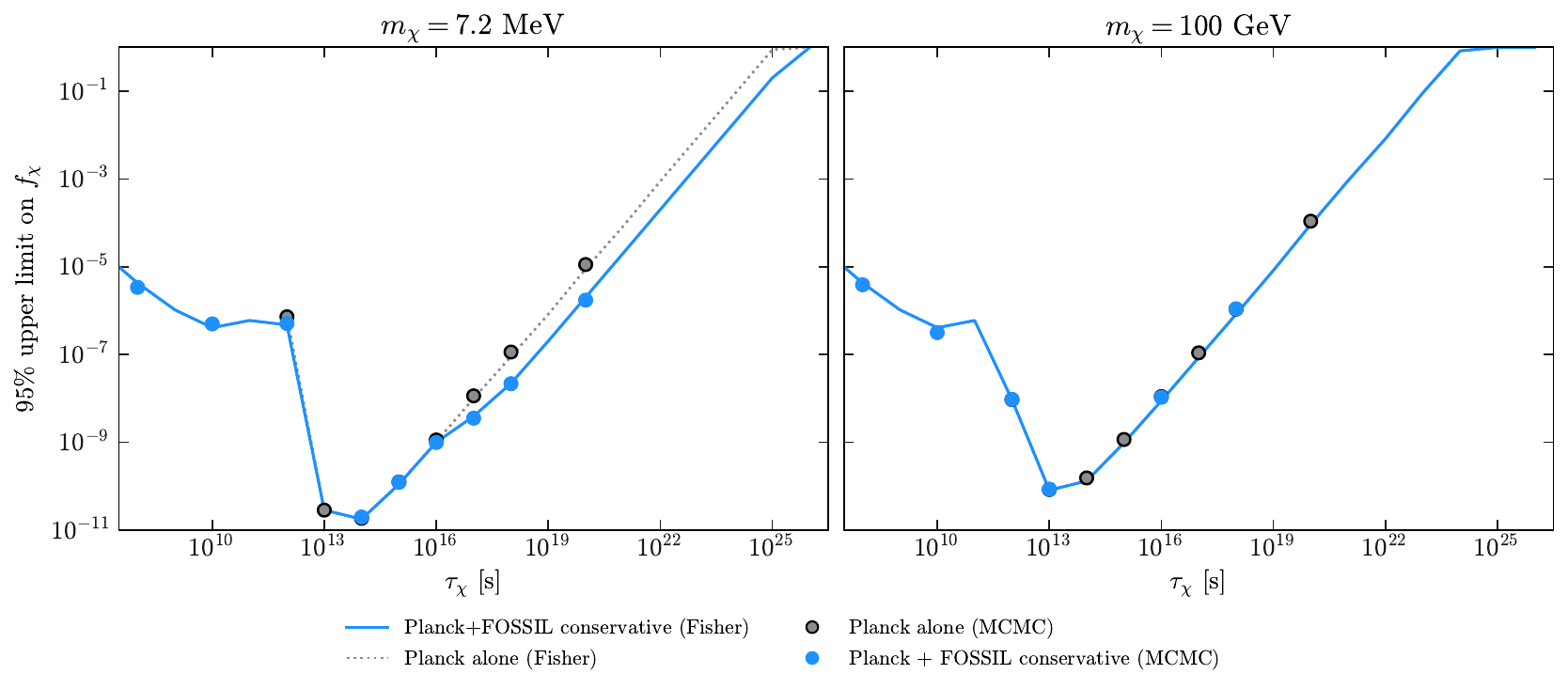}
    \caption{Fisher forecast (lines) of the 95\% upper limit on the decaying fraction at fixed lifetime for decays to $e^+e^-$ at $m_\chi=7.2$~MeV (left) and $100$~GeV (right), distortion including $1+z<4$, compared with Markov chains at fixed lifetime (circles): Planck alone (grey) and Planck+FOSSIL in the conservative configuration (blue; the chains at $\tau_\chi=10^{8}$, $10^{10}$, $10^{12}$, $10^{15}$ and $10^{17}$~s at $7.2$~MeV and at $10^{8}$, $10^{10}$ and $10^{16}$~s at $100$~GeV have $R-1=0.05$--$0.45$ for $f_\chi$, the others $R-1<0.05$).}
    \label{fig:fraction-validation}
\end{figure*}

The fraction--lifetime forecast of Sec.~\ref{sec:fraction} is validated in the same way (Fig.~\ref{fig:fraction-validation}), with chains at fixed lifetime in which $f_\chi$ is sampled linearly together with the cosmological and nuisance parameters, at $m_\chi=7.2$~MeV and $100$~GeV.  For Planck alone, the chains at $\log_{10}(\tau_\chi/{\rm s})=12$--$20$ have converged and agree with the Fisher bounds to within a factor of $1.4$.  For Planck+FOSSIL in the conservative configuration, the converged chains agree with the forecast to within a factor of $1.5$, for lifetimes from $10^{8}$~s, where the bound comes from the $\mu$ distortion alone, to $10^{18}$~s, except at $100$~GeV and $10^{12}$~s, where the bound is set by the anisotropies and the chains reproduce the Planck-alone chain.  

\section{Forecast lifetime bounds}
\label{app:fishertable}

\begin{table*}[t]
    \caption{95\% lower bounds on $\log_{10}(\tau_\chi/{\rm s})$ for $f_\chi=1$ at the six benchmark masses.  First row: Planck 2018 + lensing alone, from Markov chains (Sec.~\ref{sec:planck}).  Other rows: Planck+FOSSIL Fisher forecasts (Sec.~\ref{sec:fishermethod}) in the five configurations of Sec.~\ref{sec:nuisance}, for the two redshift coverages of the spectral distortion (Sec.~\ref{sec:coverage}), with the full treatment of the decay distortion and a flat prior on $\Gamma_\chi=1/\tau_\chi$ (Sec.~\ref{sec:fishermethod}).  The curves of Fig.~\ref{fig:mass-lifetime}, which use the free-mass chains (Sec.~\ref{sec:fishermethod}), agree with these values within $0.1$~dex; the fine-grid values are distributed with our analysis package.}
    \label{tab:fisher-bounds}
    \begin{ruledtabular}
    \begin{tabular}{lcccccc}
    Configuration & $2$~MeV & $7.2$~MeV & $100$~MeV & $1$~GeV & $100$~GeV & $1$~TeV \\
    \hline
    Planck 2018 + lensing alone (chains) & 24.42 & 24.93 & 25.35 & 24.77 & 23.95 & 23.67 \\
    \hline
    \multicolumn{7}{l}{Planck+FOSSIL, distortion integrated down to $1+z=4$} \\
    \quad Conservative ($0.5\%$) & 25.35 & 25.36 & 25.35 & 24.77 & 23.95 & 23.67 \\
    \quad Optimistic ($0.2\%$) & 25.51 & 25.51 & 25.35 & 24.77 & 23.95 & 23.67 \\
    \quad Futuristic-$y$ ($0.2\%$, $y_{\rm late}$ fixed) & 26.18 & 26.03 & 26.02 & 25.95 & 24.19 & 23.71 \\
    \quad Futuristic-fg (foregrounds fixed) & 27.28 & 27.29 & 26.21 & 25.24 & 24.40 & 23.75 \\
    \quad Perfect (foregrounds and $y_{\rm late}$ fixed) & 27.83 & 27.62 & 27.64 & 27.57 & 25.73 & 24.94 \\
    \hline
    \multicolumn{7}{l}{Planck+FOSSIL, including $1+z<4$} \\
    \quad Conservative ($0.5\%$) & 25.79 & 25.68 & 25.35 & 24.77 & 23.95 & 23.67 \\
    \quad Optimistic ($0.2\%$) & 25.96 & 25.85 & 25.36 & 24.77 & 23.95 & 23.67 \\
    \quad Futuristic-$y$ ($0.2\%$, $y_{\rm late}$ fixed) & 26.52 & 26.32 & 26.14 & 26.08 & 24.28 & 23.74 \\
    \quad Futuristic-fg (foregrounds fixed) & 27.64 & 27.56 & 26.39 & 25.39 & 24.50 & 23.79 \\
    \quad Perfect (foregrounds and $y_{\rm late}$ fixed) & 28.13 & 27.85 & 27.75 & 27.70 & 25.86 & 25.05 \\
    \end{tabular}
    \end{ruledtabular}
\end{table*}

\begin{table*}[t]
    \caption{As Table~\ref{tab:fisher-bounds}, for decays to two photons, at nine of the 49 masses of the right panel of Fig.~\ref{fig:mass-lifetime}.}
    \label{tab:fisher-bounds-photon}
    \begin{ruledtabular}
    \begin{tabular}{lccccccccc}
    Configuration & 10~keV & 100~keV & 1~MeV & 2~MeV & 7.2~MeV & 100~MeV & 1~GeV & 100~GeV & 1~TeV \\
    \hline
    Planck 2018 + lensing alone (chains) & 25.03 & 24.64 & 24.36 & 24.16 & 24.46 & 24.53 & 24.11 & 23.73 & 23.75 \\
    \hline
    \multicolumn{10}{l}{Planck+FOSSIL, distortion integrated down to $1+z=4$} \\
    \quad Conservative ($0.5\%$) & 25.03 & 24.64 & 24.36 & 24.16 & 24.47 & 24.53 & 24.11 & 23.73 & 23.75 \\
    \quad Optimistic ($0.2\%$) & 25.03 & 24.64 & 24.36 & 24.17 & 24.47 & 24.53 & 24.11 & 23.73 & 23.75 \\
    \quad Futuristic-$y$ & 25.20 & 24.65 & 24.44 & 24.35 & 24.49 & 24.53 & 24.11 & 23.73 & 23.75 \\
    \quad Futuristic-fg & 25.03 & 24.64 & 25.07 & 25.21 & 25.10 & 24.53 & 24.11 & 23.73 & 23.75 \\
    \quad Perfect & 26.64 & 25.38 & 25.91 & 25.90 & 25.51 & 24.70 & 24.80 & 23.81 & 23.80 \\
    \hline
    \multicolumn{10}{l}{Planck+FOSSIL, including $1+z<4$} \\
    \quad Conservative ($0.5\%$) & 25.03 & 24.64 & 24.36 & 24.17 & 24.47 & 24.53 & 24.11 & 23.73 & 23.75 \\
    \quad Optimistic ($0.2\%$) & 25.03 & 24.64 & 24.36 & 24.18 & 24.47 & 24.53 & 24.11 & 23.73 & 23.75 \\
    \quad Futuristic-$y$ & 25.25 & 24.65 & 24.49 & 24.42 & 24.50 & 24.53 & 24.11 & 23.73 & 23.75 \\
    \quad Futuristic-fg & 25.03 & 24.64 & 25.12 & 25.26 & 25.15 & 24.53 & 24.11 & 23.73 & 23.75 \\
    \quad Perfect & 26.72 & 25.50 & 26.01 & 25.99 & 25.61 & 24.76 & 24.87 & 23.83 & 23.81 \\
    \end{tabular}
    \end{ruledtabular}
\end{table*}

Table~\ref{tab:fisher-bounds} lists the Planck-only constraints and the Planck+FOSSIL forecasts of the lifetime bound at fixed mass discussed in Sec.~\ref{sec:results} for decays to $e^+e^-$, and Table~\ref{tab:fisher-bounds-photon} the corresponding forecasts for decays to photons.

\clearpage
\bibliography{references}
\end{document}